\documentclass[%
 reprint,
 nofootinbib,
 nobibnotes,
 amsmath,amssymb,
 aps,physrev,
]{revtex4-2}

\usepackage{graphicx}
\usepackage{dcolumn}
\usepackage{bm}
\usepackage{xcolor}
\usepackage{booktabs}

\usepackage[utf8]{inputenc}
\usepackage[T1]{fontenc}
\usepackage{mathptmx}
\usepackage{etoolbox}

\usepackage{physics}

\usepackage{subcaption}

\graphicspath{{./}}

\usepackage{hyperref}
\hypersetup{
    pdftitle={Regimes of Pearling Dynamics in Tubular Vesicles},
    pdfauthor={Maxim Shishkin},
    pdfsubject={Regimes of Pearling Dynamics in Tubular Vesicles},
    pdfkeywords={vesicle, pearling instability, soft matter},
    colorlinks=true,
    linkcolor=red,
    citecolor=black,
    filecolor=magenta,
    urlcolor=cyan
}

\begin{document}

\title{Regimes of Pearling Dynamics in Tubular Vesicles}

\author{M. A. Shishkin}
\email{max.shishckin2011@gmail.com}
\affiliation{Landau Institute for Theoretical Physics of the RAS, Chernogolovka, Moscow Region 142432, Russia}
\affiliation{HSE University, Moscow 101000, Russia}

\author{E. S. Pikina}
\affiliation{Landau Institute for Theoretical Physics of the RAS, Chernogolovka, Moscow Region 142432, Russia}
\affiliation{Oil and Gas Research Institute, RAS, Gubkina 3, Moscow 119917, Russia}

\date{}

\begin{abstract}

The pearling instability of lipid vesicles is investigated numerically for two types of forcing: an end-localized force and extensional flow.
For the end-localized force, the front-propagation scenario is reproduced. For extensional flow, an asymptotic expression for the critical strain rate is obtained, the localization of fastest-growing modes at the center is demonstrated, and the role of initial noise in determining pearl formation patterns is shown.
After the first generation of pearls has formed, the dynamics differ fundamentally between the two cases. A constant end-localized force leads to quasi-equilibrium pearl-coarsening dynamics, for which an effective description is constructed using the family of free pearls (localized stationary shapes) obtained in this work. In extensional flow, by contrast, continued elongation results in the formation of secondary pearls.

\end{abstract}


\maketitle

\section{Introduction}

Lipid vesicles are closed shells formed by the self-assembly of phospholipids into a bilayer. The membrane separates the internal fluid from the external fluid and simultaneously exhibits two key mechanical properties: resistance to bending and nearly complete local surface incompressibility. Vesicles therefore provide a convenient model system for studying the mechanics of cell membranes and their response to external stresses~\cite{Seifert1997,Dimova2020}. Unlike an ordinary fluid--fluid interface, whose shape is governed primarily by surface tension, vesicle dynamics depend substantially on the bending elasticity of the bilayer and on the kinematic constraint that preserves its local area.

In the infinitely thin fluid-film approximation, the principal contribution to the deformation energy of a symmetric bilayer is given by the Helfrich energy, which depends on the local principal curvatures of the membrane~\cite{Helfrich1973}; in the mathematical literature, the corresponding functional is known as the Willmore energy~\cite{willmore1965note}. The low permeability and weak extensibility of the membrane allow the vesicle volume $V$ and area $S$ to be treated as conserved quantities. The equilibrium shape is therefore determined by the dimensionless reduced volume
\[
    \mathcal{V}=\frac{V}{V_S}\leq 1,
    \qquad
    V_S=\frac{4\pi}{3}\left(\frac{S}{4\pi}\right)^{3/2},
\]
where $V_S$ is the volume of a sphere with surface area $S$. Depending on $\mathcal V$, the minimum of the bending energy may correspond not only to a sphere but also to prolate, oblate, and stomatocyte shapes~\cite{Seifert1991,Lipowsky1991,Seifert1995,Seifert1997}. In this formulation, the surface tension $\sigma$ acts as a Lagrange multiplier that enforces local area conservation. In general, it is nonuniform and must be determined self-consistently from the force balance and the condition that the surface velocity is divergence-free.

One of the most characteristic manifestations of the competition between surface tension and bending elasticity is the pearling instability. As it develops, an initially tubular region of the membrane transforms into a sequence of bulges connected by thin necks. This structure resembles the breakup of a cylindrical liquid thread due to the Rayleigh--Plateau instability~\cite{Tomotika1935}; however, the surface incompressibility and bending modulus of the membrane fundamentally alter both the onset condition and the perturbation dynamics. For an infinite cylindrical vesicle of radius $R$, the uniform state becomes unstable to long-wavelength axisymmetric perturbations when
\[
    \sigma R^2>\frac{3}{2}\kappa,
\]
where $\kappa$ is the bending modulus~\cite{Goldstein1996,Gurin1996,Powers2010}. Thus, pearling occurs when the reduction in tension energy due to radius modulation overcomes the membrane's resistance to bending.

Following the initial experiments by Bar-Ziv and Moses~\cite{Bar-Ziv1994}, the pearling instability was observed under various types of external forcing. It was induced using optical tweezers~\cite{Bar-Ziv1994,Bar-Ziv1997,Bar-Ziv1998,Bar-Ziv1999}, extensional flow~\cite{Kantsler2008}, changes in the spontaneous curvature of the membrane~\cite{Chaieb1998,Tsafrir2001,Campelo2007a}, a magnetic field in ferromagnetic vesicles~\cite{Menager2002}, an electric field~\cite{Sinha2013}, osmotic forcing~\cite{Yanagisawa2008,Sanborn2012,Al-Izzi2018}, and an acoustofluidic field~\cite{Wang2025}. The diversity of these protocols emphasizes that the immediate cause of the instability is not the specific nature of the external force, but rather the state of stress it creates in the membrane. 

Beyond these model systems, pearled morphologies are observed in various biological membrane structures. They arise, in particular, during axonal damage~\cite{Riccobelli2021,Datar2019}, proplatelet formation before fragmentation~\cite{Leon2025}, and the remodeling of mitochondrial cristae~\cite{Landoni2024,Sturm2025}. Similar pearls-on-a-string structures are also observed in vivo and have been associated with the osmotic state of the membrane and myosin activity~\cite{Griswold2025}. These observations underscore the general nature of the pearling instability and its relevance to the dynamics of tubular membrane structures~\cite{lee1988dynamic,Bar-Ziv1999}.

The first theoretical descriptions of the pearling instability were developed for a nearly cylindrical membrane in the linear approximation. Models of laser-induced instability considered constant surface tension~\cite{Nelson1995,Goldstein1996,Gurin1996,Powers2010}, time-dependent surface tension~\cite{Granek1995}, and spatial tension gradients~\cite{Olmsted1997}. Constant-tension analysis was also used to describe the propagation speed of the pearling front~\cite{Bar-Ziv1997,Goldstein1996}. An important refinement was introduced by Boedec, Jaeger, and Leonetti~\cite{Boedec2014}, who determined the tension distribution together with the flow from the tangential force balance and the surface incompressibility condition. This formulation does not change the instability threshold for an infinite cylinder, but substantially modifies its dispersion relation. The evolution of already formed pearls during continued pulling of the membrane into an optical trap was considered separately in Ref.~\cite{Coveas1997}. Within a weakly nonlinear model that neglects the influence of bulk dynamics, the regimes of absolute and convective instability were investigated in Ref.~\cite{Tchoufag2022}.

For a finite vesicle, a description based on a prescribed uniform tension is insufficient. The tension arises as a nonlocal response of the incompressible membrane to external forcing and depends on the instantaneous shape. The problem formulation must therefore include a specific forcing protocol.

This feature is particularly evident in extensional flow. In the experiments of Kantsler et al.~\cite{Kantsler2008}, a critical strain rate was identified for sufficiently deflated vesicles, above which unbounded elongation begins; at still stronger forcing, the formation of multiple pearls was observed. Numerical studies of elongated vesicles and their shape transitions were performed in Refs.~\cite{Narsimhan2014,Narsimhan2015}. These studies showed that classical theories for an infinite cylinder capture the qualitative physics of flow-induced pearling instability, but that the finite length and the flow-induced nonuniformity of the tension are essential for interpreting the experiment~\cite{Goldstein1996,Powers2010,Boedec2014,Narsimhan2015}. Subsequent advances in methods for holding a vesicle near the stagnation point of an extensional flow enabled more detailed studies of its dynamics and relaxation after strong extension~\cite{Kumar2020b,Kumar2020,Kumar2021}.

Despite this progress, several interrelated questions remain for finite, highly elongated vesicles. First, it is necessary to determine how the self-consistent tension profile and finite length modify the threshold and spatial structure of the fastest-growing perturbations. Second, the effect of competition between the end-initiated front and perturbations already present in the central region of the vesicle on the order of pearl formation must be established. Finally, the initial linear stage does not determine the subsequent fate of the chain of pearls: under one protocol, it may approach a long-lived quasistationary state, whereas under another, elongation continues.

In this work, we investigate pearl formation and the subsequent nonlinear dynamics in a finite axisymmetric vesicle under two fundamentally different protocols. In the first case, an external force of fixed amplitude is localized near the ends of the vesicle. In the second case, the vesicle is deformed by the distributed forcing of a steady extensional flow.

The paper is organized as follows. We first formulate the governing equations for membrane mechanics and viscous flow. We then consider the effect of a force localized near the vesicle ends, including front propagation, quasi-equilibrium free pearls, and their slow coarsening. Next, we examine the pearling instability in extensional flow, including linear stability analysis of the dynamics, the role of initial perturbations, and the formation of secondary pearls. In the final section, we compare the two regimes and discuss the limitations of the model and directions for future research.

The main results are as follows.

\begin{itemize}
\item For a localized force, direct numerical simulations reproduce the front-propagation scenario~\cite{Bar-Ziv1994,Bar-Ziv1997,Goldstein1996,Olmsted1997}. We describe the quasi-equilibrium stage of slow pearl coarsening using the one-parameter family of stationary shapes that we identify as free pearls.
\item For extensional flow, we derive an asymptotic expression for the critical strain rate and show that the fastest-growing modes are localized on the scale of the geometric mean of the vesicle length and radius, explaining why the first pearls appear at the center of the vesicle in the experiment~\cite{Kantsler2008}.
\item We show that even below the critical strain rate, once the system enters the regime of unbounded elongation~\cite{Shishkin2026a}, pearl formation is inevitable at late times, although the resulting pearls have a smaller radius.
\end{itemize}

\section{Governing Equations}\label{sec:model_eqs}

We describe lipid bilayers as infinitely thin liquid films of various shapes immersed in a viscous fluid. 
\subsection{Bilayer mechanics}
The shape of the vesicle is associated with the Helfrich bending energy\cite{Helfrich1973}:
\begin{equation}
\mathcal{F}_\kappa \ =\ \int \frac{\kappa }{2}\left(\frac{1}{R_{1}} +\frac{1}{R_{2}}\right)^{2} d S,\label{eq:helfrich_energy}
\end{equation}
where the integration is performed over the vesicle surface, $\displaystyle \kappa $ is the bending modulus,
and $\displaystyle R_{1} ,R_{2}$ are the principal radii of curvature. 
The deviation of the local surface density of lipid molecules from its equilibrium value gives rise to surface tension $\sigma$. Under the assumption of membrane incompressibility, $\sigma$ is determined from the condition of a vanishing surface divergence of the velocity field.

The surface forces exerted by the bilayer on the surrounding fluid can naturally be divided into the Helfrich force and the force associated with surface tension~\cite{Gurin1996, Lebedev2008}:
\begin{equation}
\mathbf{f}_{\kappa } =\kappa \ \mathbf{n}\left(\frac{H^{3}}{2} -2HK+\Delta ^{\perp } H\right),\label{eq:force_hel}
\end{equation}
\begin{equation}
\mathbf{f}_{\sigma } =\nabla ^{\perp } \sigma -\mathbf{n} \ \sigma H,
\label{eq:force_sigma}
\end{equation}
where $ H={1}/{R_{1}} +{1}/{R_{2}}$ is the mean curvature, $ {K=R^{-1}_{1} R^{-1}_{2}}$ is the Gaussian curvature, $\displaystyle \mathbf{n}$ is the normal vector to the bilayer surface, and $\displaystyle \nabla ^{\perp }$ and $\displaystyle \Delta ^{\perp }$ are the gradient and Laplace--Beltrami operators on the manifold defined by the vesicle surface shape.
External surface forces $\mathbf{f}_{\text{ext}}$ may also be applied to the membrane and, through it, to the fluid, as in Section~\ref{sec:edge_force}.

\subsection{Quasistatic approximation for the surrounding fluid}
For the pearling instability, the relevant time and velocity scales are set by the balance between bending energy and viscous dissipation at the characteristic length scale set by the equilibrium vesicle radius at its center, $R_0$.

\begin{equation}
t_\kappa=\frac{\eta }{\kappa } R_0^{3} ,\ v_\kappa=\frac{\kappa }{\eta }\frac{1}{R_0^{2}}.
\end{equation}
Since the Reynolds number is small in this case, ${\mathrm{Re}={\kappa \varrho}/{(a \eta^2)}\ll 1}$, the fluid flow 
is described by the Stokes equation\cite{Seifert1997}:
\begin{equation}
\ -\eta \Delta \mathbf{v} =-\nabla p +\mathbf{F},\label{eq:Stokes_eq}
\end{equation}
where $\displaystyle \mathbf{v}$ is the flow velocity,  $\displaystyle p$ is the pressure, $\displaystyle \eta $ is the dynamic viscosity, and $\mathbf{F}$ is the body-force density applied to the fluid; the pressure $p$ is determined by the fluid incompressibility condition ${\div{ \mathbf{v}}=0}$. 

Thus, the fluid velocity near the vesicle is determined by the current state of the bilayer, namely, by the surface forces acting on the membrane and the external flow.

\subsection{Coupling between membrane dynamics and the surrounding fluid}
Because of effective impermeability and the no-slip condition, the local bilayer velocity coincides with the fluid velocity (which is consequently continuous across the bilayer). The surface incompressibility condition then yields a zero surface divergence of the velocity:
\begin{equation}\label{eq:surface_div_vel}
{\nabla ^{\perp }\cdot\mathbf{v} =0} . 
\end{equation}

By virtue of the Stokes equation \eqref{eq:Stokes_eq}, the membrane-induced velocity is linear in the forces exerted on the fluid by the membrane. Therefore, the condition of a surface-divergence-free velocity \eqref{eq:surface_div_vel} becomes a linear nonlocal integral equation for the surface tension $\displaystyle \sigma $.

Thus, the model described above defines a closed procedure for calculating the vesicle-shape dynamics. At each time step, the surface tension distribution $\sigma$ is determined from the surface incompressibility condition for the current bilayer shape. The velocity field of the surrounding fluid is then calculated from the combined membrane and external forces, and its normal component at the surface determines the subsequent change in vesicle shape.

Details of the numerical scheme for modeling the dynamics are given in Appendix~\ref{app:gov_pril}; a more detailed description is provided in~\cite{Shishkin2026, Shishkin2026a}.
The following notation is used throughout: $L$ denotes the half-length of the vesicle, $R$ its radius at the center, and $R_0$ the equilibrium radius of the vesicle at its center.
Lengths are measured in units of $R_0$, surface tension in units of $\kappa/R_0^2$, and time in units of $t_\kappa$ (rates in units of $t_\kappa^{-1}$).

\section{End-Localized Pulling Force}\label{sec:edge_force}

\subsection{Problem formulation}
\begin{figure}
	\centering
	\includegraphics[width=0.8\linewidth]{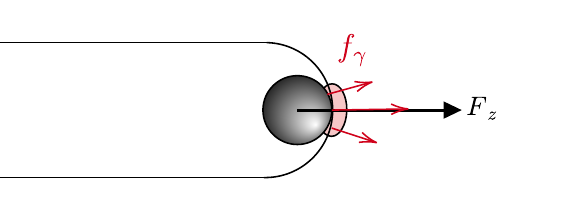}
	\caption{Schematic representation of the force modeling end-localized pulling of a vesicle by optical tweezers.}
	\label{fig:appex_force}
\end{figure}

Because we are interested in the development of pearling instability along the entire vesicle, we do not model the hydrodynamics near the ends in detail. Instead, the external forcing is modeled as an effective localized normal surface force applied near both ends of the vesicle and having a Gaussian profile. We denote the transverse and longitudinal localization scales by $w_b$ and $w_z$, respectively:
\begin{multline}
	f_\gamma = \gamma \frac{\exp(-({\rho} /w_{b})^{2})}{w_{b}^{2}}\times \\
	\times \left(\exp\left(-({z} -L)^{2} /w_{z}^{2}\right) + \exp\left(-({z} +L)^{2} /w_{z}^{2}\right)\right) ,\label{eq:bead_force}
\end{multline}
where $L$ is the instantaneous half-length of the vesicle. The first and second terms describe the forcing near $z=L$ and $z=-L$, respectively. The resulting forcing stretches the vesicle along the $z$ axis. A sketch illustrating the problem formulation is shown in Fig.~\ref{fig:appex_force}. This formulation qualitatively corresponds to the experimental protocol of Bar-Ziv et al.~\cite{Bar-Ziv1998}, in which a particle (silica bead) inside the vesicle is moved with optical tweezers and exerts a localized pulling force on the membrane.

In what follows, we consider the case in which the forcing amplitude $\gamma$ and the widths $w_b$ and $w_z$ are independent of time. This formulation corresponds to an approximation in which the optical tweezers maintain an approximately constant pulling force.

\subsection{Pearling front propagation}
Below, we consider the development of pearling instability starting from the equilibrium vesicle shape described in Appendix~\ref{app:equilib_shape}. At $t=0$, the external force with the profile given by Eq.~\eqref{eq:bead_force} is switched on instantaneously and is subsequently maintained at a constant amplitude $\gamma$. Initially, the characteristic tension induced by the external forcing can be estimated from the force balance on the scale of the radius $R_0$, which gives $\sigma_\gamma\sim \gamma /R_0$.

In addition to inducing surface tension, the pulling-force profile under consideration causes a slow global relaxation of the shape: longitudinal extension is accompanied by a decrease in the radius of the tubular region. The characteristic velocity of this global deformation can be estimated from the Stokes equation as $v_{\mathrm{stretch}}\sim \gamma / (\eta L)$. For the parameters considered here, this rate is smaller than the characteristic rate of pearling-instability development by a factor of order $(L/R)$. Thus, the regime under consideration exhibits a separation of time scales: $t_{\mathrm{pearling}}\ll t_{\mathrm{stretch}}$. Front propagation can therefore be treated adiabatically against the background of the overall elongation.

\begin{figure*}
	\centering
	\begin{minipage}[b]{0.63\linewidth}
		\centering
		\begin{subfigure}[b]{\linewidth}
			\centering
			\includegraphics[width=\linewidth]{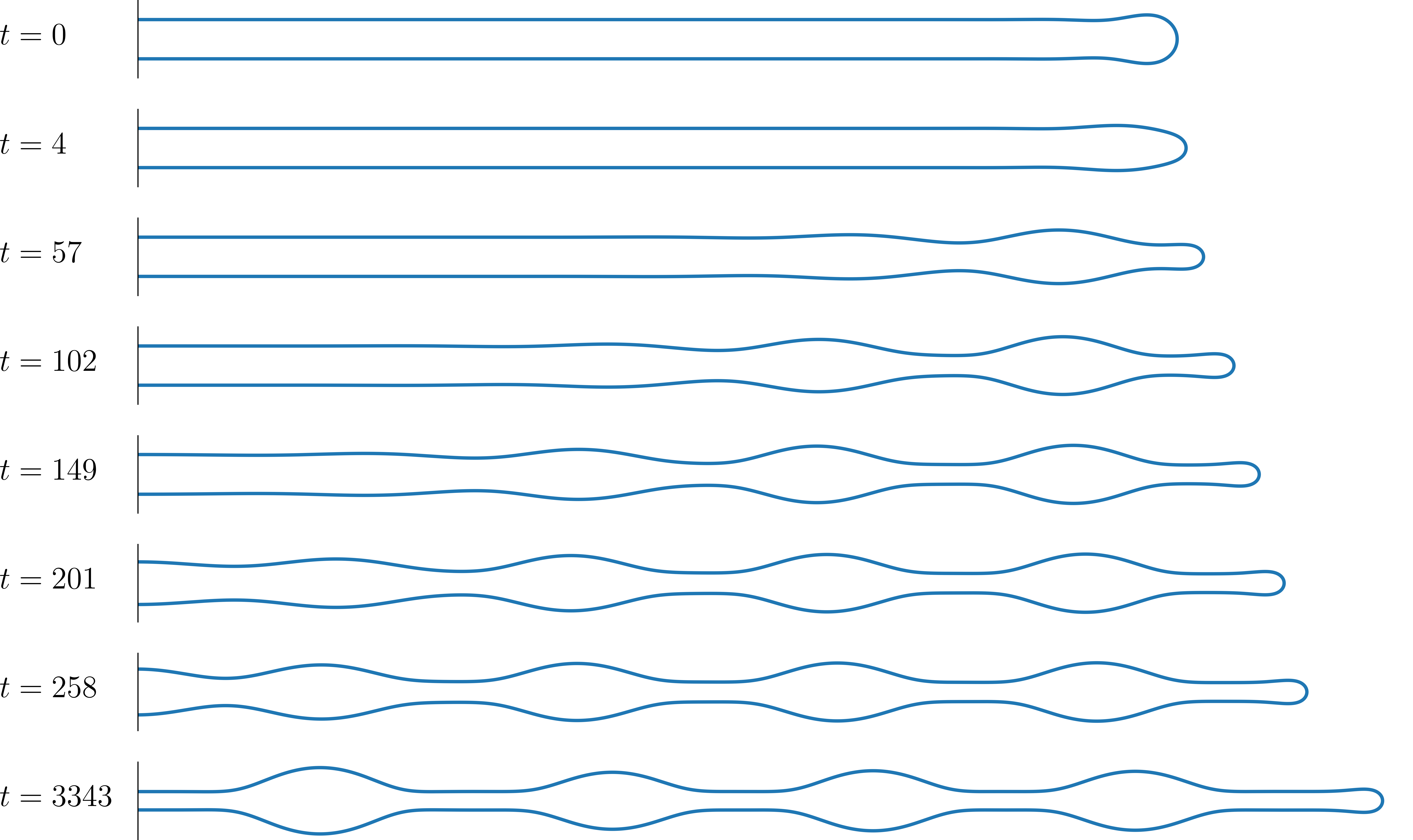}
			\caption{Snapshots of propagation from the ends toward the center.}
			\label{fig:Pearling_bead_front_snapshots}
		\end{subfigure}
	\end{minipage}
	\hfill
	\begin{minipage}[b]{0.35\linewidth}
		\centering
		\begin{subfigure}[b]{\linewidth}
			\centering
			\includegraphics[width=\linewidth]{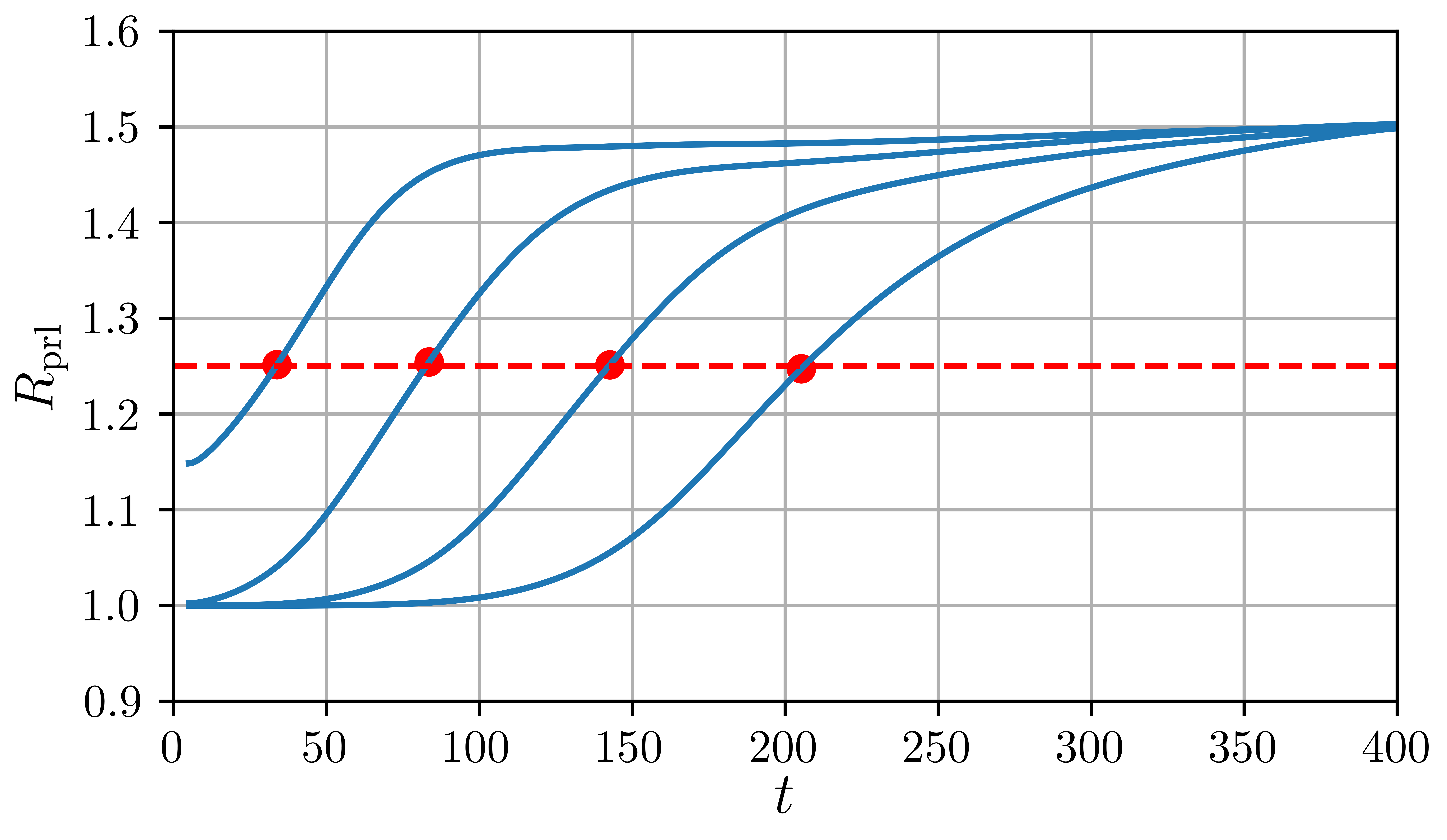}
			\caption{Radii of the emerging pearls.}
			\label{fig:Pearling_bead_front_radii}
		\end{subfigure}
		
		\vspace{0.5em}
		
		\begin{subfigure}[b]{\linewidth}
			\centering
			\includegraphics[width=\linewidth]{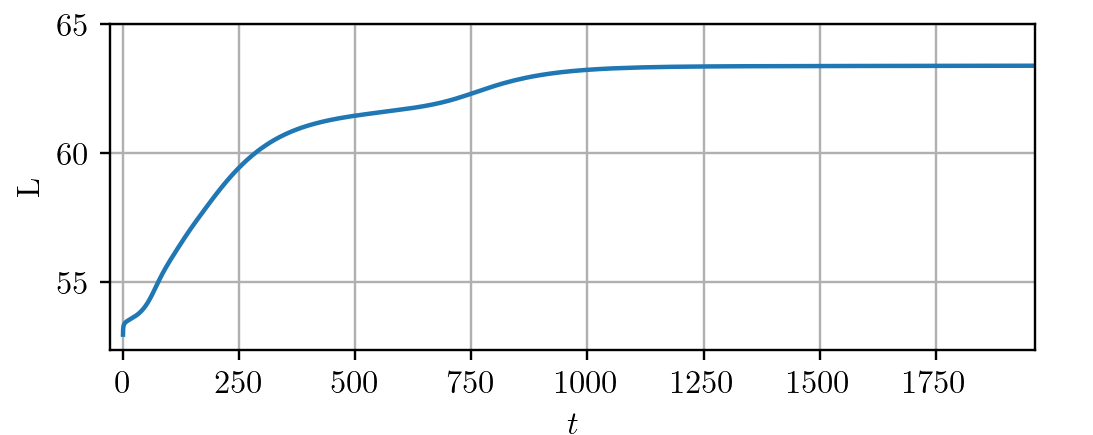}
			\caption{Vesicle half-length $L$ during front propagation.}
			\label{fig:Pearling_bead_front_length}
		\end{subfigure}
	\end{minipage}
	
	\caption{Development of pearling instability under end-localized pulling for $\mathcal{V}\approx 0.2$ and $\gamma=8$ (in units of $\kappa/R_0$). For compactness, only one half of the symmetric vesicle is shown in panel~(a). The dashed line in panel~(b) marks the threshold for departure from the linear regime. Time is in units of $t_\kappa$.}
	\label{fig:Pearling_bead_front}
\end{figure*}

Figure~\ref{fig:Pearling_bead_front} shows the development of the vesicle dynamics for a reduced volume $\mathcal{V}\approx 0.2$ and a force amplitude $\gamma=8$ (in units of $\kappa/R_0$). Pearling instability initially develops near the vesicle ends. This occurs because both the initial geometric nonuniformity of the equilibrium shape (Appendix~\ref{app:equilib_shape}) and the localized external forcing are present in these regions. The resulting nonlinear structure then propagates toward the central region of the vesicle.
The same figure also shows the radii of the emerging pearls and the vesicle half-length $L$ as functions of time. For a practical determination of when an individual pearl exits the linear stage, we used the working criterion $R_\mathrm{prl}>1.25 R_0$, indicated by the dashed line.

At $t\gtrsim t_{qs}\sim1000$ (in units of $t_\kappa$), all observed pearls have already formed, and the characteristic geometric parameters of the configuration change much more slowly than during the front-propagation stage. We refer to this stage as quasistationary.
The slowing of the dynamics is clearly seen in panel~(c) of Fig.~\ref{fig:Pearling_bead_front}.

The quasistationary state arises because the total external pulling force remains approximately constant as the vesicle length increases, whereas the effective elastic response of the membrane increases with elongation. Under strong extension, almost the entire volume is concentrated in the pearls, whose radii vary much less than the lengths of the tubes connecting them. Therefore, the area of the tubular regions remains approximately constant, $LR\sim S_\mathrm{tube}\sim\mathrm{Const}$. The Helfrich energy~\eqref{eq:helfrich_energy} of the tubular region then scales as $\mathcal F_\kappa\sim\kappa L/R\sim\kappa L^2/S_{\mathrm{tube}}$. Thus, the energy grows superlinearly with length, and the corresponding restoring force increases and ultimately balances the external forcing.

\subsection{Free pearls as localized stationary shapes}
The simulations (Fig.~\ref{fig:Pearling_bead_front}) show that, after forming, the pearls retain their shape for a time much longer than their characteristic formation time. This allows an individual pearl to be regarded as a localized quasi-equilibrium object. Below, we present an analytical description of individual pearls as localized stationary shapes, i.e., solutions of the balance equation~\eqref{eq:normal_balance}.
Because the Helfrich energy~\eqref{eq:helfrich_energy} is scale invariant, the radius of the cylinder at infinity can be fixed without loss of generality. 
Once the radius at infinity $R_\infty$ is fixed, the stationary localized solutions form a one-parameter family. The maximum pearl radius $R_\mathrm{prl}$ can be chosen as the parameter; equivalently, the corresponding surface tension $\sigma$ can be used.
The pressure jump is then determined by the balance condition at infinity, $\Delta p=\sigma/R_\infty -\kappa/(2R_\infty^3)$.

\begin{figure}
	\centering
	\includegraphics[width=0.95\linewidth]{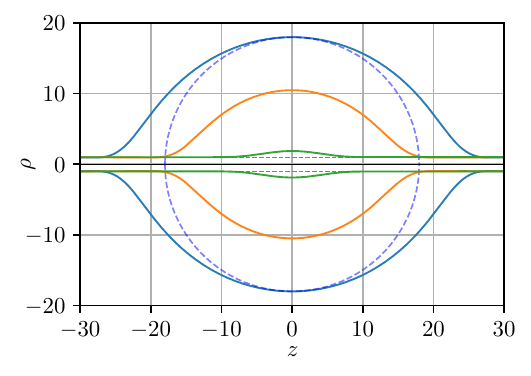}
	\caption{Shapes of free pearls: localized solutions of the normal force balance equation. Pearls are shown by solid lines, the corresponding asymptotic cylinder radius by a black dashed line, and, for the largest pearl, the corresponding spherical shape by a blue dashed line.}
	\label{fig:Free_pearls}
\end{figure}

\begin{figure}
	\centering
	\includegraphics[width=0.9\linewidth]{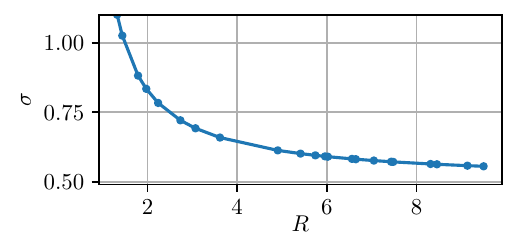}
	\caption{Surface tension (in units of $\kappa/R_\infty^2$) as a function of the free-pearl radius (in units of $R_\infty$). }
	\label{fig:Free_pearls_sigma_of_R}
\end{figure}

The localization of the solution can be verified by linearizing the balance equation about the cylindrical state as $|z|\to\infty$. In this approximation, small deviations from the cylindrical radius have solutions that decay exponentially over the scale of the radius $R_\infty$; consequently, the effect of the pearl on the membrane profile decreases with distance from its center. In this sense, the pearl is a localized object~\cite{Bozic2001}.
Several such solutions are shown in Fig.~\ref{fig:Free_pearls}; the corresponding dimensionless surface tension as a function of the pearl radius is shown in Fig.~\ref{fig:Free_pearls_sigma_of_R}.

The surface tension is a decreasing function of the radius. Its asymptotic behavior can be determined for large pearls, $R_\mathrm{prl}\gg R_\infty$, for which a substantial portion of the surface is nearly spherical.
Therefore, as a first approximation, the spherical balance in the region of maximum radius can be used and matched to the balance on the asymptotic cylinder:
\begin{equation}
\frac{\sigma}{R_\infty}-\frac{\kappa}{2R_\infty^3}\approx\frac{2\sigma}{R_\mathrm{prl}},
\end{equation}
and hence
\begin{equation}
\sigma R_{\infty }^{2} \approx\frac{\kappa }{2}( 1\ +\ 2R_{\infty } /R_\mathrm{prl}).
\end{equation}
The asymptotic expression for the equilibrium pressure jump is also readily obtained:
\begin{equation}\label{eq:dp_pearl}
\Delta p \approx \kappa \frac{1}{R_\mathrm{prl} R_\infty^2}.
\end{equation}

The limit $\sigma R_\infty^2\to\kappa/2$ coincides with the result of Ref.~\cite{Powers2002} for the equilibrium configuration of a thin cylindrical tube connected to a ring of large radius. This agreement provides an independent check of the asymptotic result.

The family of solutions obtained here can be associated with branch B in the classification of Ref.~\cite{Jelercic2017}; in our case, it corresponds to the infinite-period limit. This limit is not explicitly considered in Ref.~\cite{Jelercic2017}.

The corresponding branch of localized solutions at zero spontaneous curvature, $c_0=0$, is not discussed in Ref.~\cite{Meiners2026}. However, for $c_0=0.48$, the authors also found a branch B containing a localized pearl (Fig.~13).

\subsection{Quasi-equilibrium coarsening dynamics}

\begin{figure*}
    \centering
    \begin{subfigure}[b]{0.6\linewidth}
        \centering
        \includegraphics[width=\linewidth]{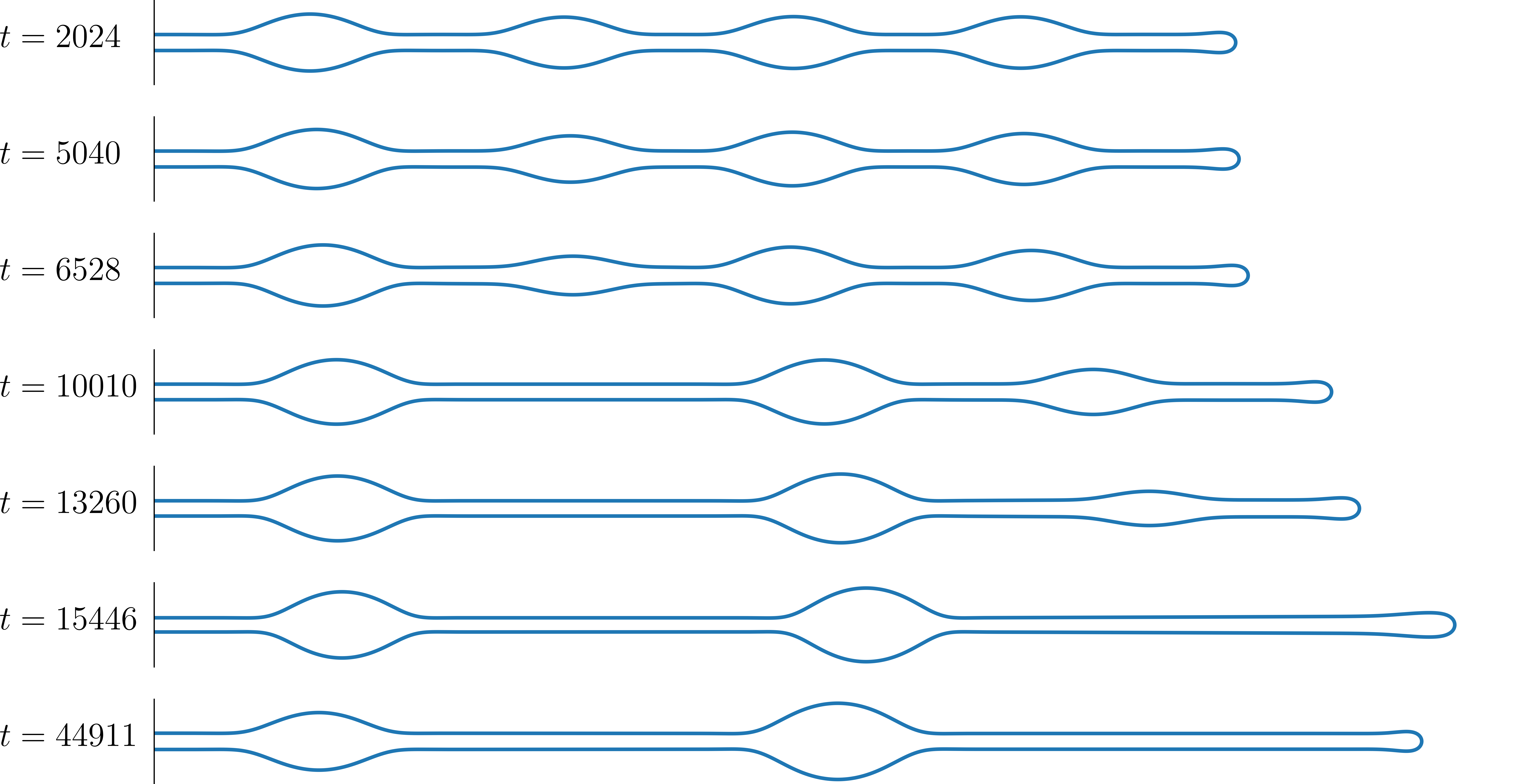}
        \caption{Snapshots of the late-time dynamics.}
    \end{subfigure}
    \begin{subfigure}[b]{0.38\linewidth}
        \centering
        \includegraphics[width=\linewidth]{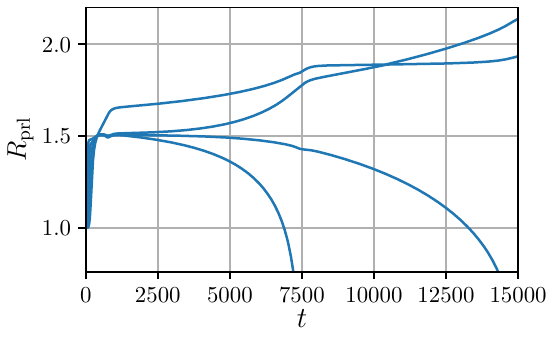}
        \caption{Pearl radii during absorption.}
    \end{subfigure}
    \caption{Slow coarsening dynamics after pearl formation. Individual pearls are absorbed by larger neighboring pearls.}
    \label{fig:Pearling_bead_coarsening}
\end{figure*}

When the simulation is continued after the chain of pearls has formed, the system does not proceed directly to a stationary state. Instead, slow coarsening dynamics is observed: individual pearls are absorbed by larger neighboring pearls, as shown in Fig.~\ref{fig:Pearling_bead_coarsening}.

This late-time dynamics differs qualitatively from the situation considered in the experiment of Ref.~\cite{Bar-Ziv1994}, in which the optical forcing directly draws a membrane segment into the trapping region, entraining the pearls. The late stage of the dynamics was considered in Ref.~\cite{Coveas1997}, where the pearl velocity was found to be lower than the membrane velocity by a factor of $R_\mathrm{prl}/R_\mathrm{tube}$.

In the formulation considered here, the external force is localized near the ends and does not produce an analogous effect.

\begin{figure*}
	\centering
	\begin{subfigure}[b]{0.85\linewidth}
		\centering
		\includegraphics[width=\linewidth]{pic/pearling_bead/Pearling_bead_Vcal=0.205_g=8sigma_on_pearls}
		\caption{Vesicle profile and surface-tension distribution.}
		\label{fig:Pearling_bead_Vcal=0.205_g=8sigma_on_pearls}
	\end{subfigure}
	\begin{subfigure}[b]{0.85\linewidth}
		\centering
		\includegraphics[width=\linewidth]{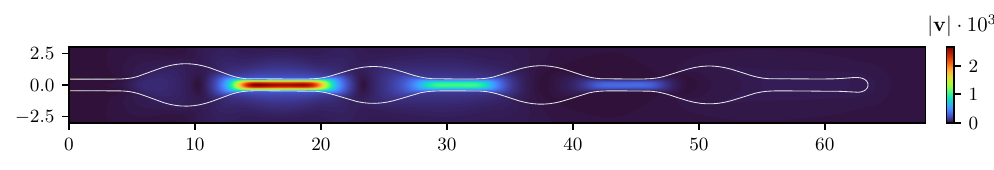}
		\caption{Bulk fluid-flow pattern.}
		\label{fig:Pearling_bead_Vcal=0.205_g=8_flow_plot}
	\end{subfigure}
	\caption{Slow quasi-equilibrium dynamics at an intermediate time $t=3\cdot 10^3 t_\kappa$. In panel~(b), color indicates the magnitude of the fluid velocity (in units of $v_\kappa$).}
	\label{fig:Pearling_bead_Vcal=0.205_g=8_slow_dyn}
\end{figure*}

The quasi-equilibrium dynamics can be described as follows.
After the pearls form, each relaxes toward a near-equilibrium profile. Because the pearl radii differ slightly, their corresponding quasi-equilibrium values of surface tension and pressure also differ. 
As a result, surface-tension and pressure gradients develop along the connecting tubes. This is illustrated in Fig.~\ref{fig:Pearling_bead_Vcal=0.205_g=8_slow_dyn}. 
In the quasi-equilibrium approximation, fluid flows from a region of higher pressure to a region of lower pressure. In the present case, because $\Delta p$ decreases with radius [see Eq.~\eqref{eq:dp_pearl}], the fluid flow is directed from smaller pearls toward larger ones. 

We now explain why this dynamics is slow.
The flow in the connecting tube is viscous. Therefore, for a tube of radius $R_\mathrm{tube}$ and length $L_\mathrm{tube}$, the characteristic flow velocity is estimated as $v\sim(\Delta p/\eta L_{\mathrm{tube}})R_\mathrm{tube}^2$, where $\Delta p$ is estimated using Eq.~\eqref{eq:dp_pearl}. The volumetric flow rate is of order $Q\sim v R_\mathrm{tube}^2$. Comparing it with the rate of change of the pearl volume, $dV_\mathrm{prl}/dt\sim R_\mathrm{prl}^2 dR_\mathrm{prl}/dt$, we obtain
\begin{equation}
	\frac{1}{R_\mathrm{prl}}\frac{dR_\mathrm{prl}}{dt}\sim \frac{\kappa}{\eta}  \frac{R_\mathrm{tube}^2}{R_\mathrm{prl}^4 L_\mathrm{tube}},
\end{equation}
so that the characteristic time scale for pearl absorption increases because both the pearl radii $R_\mathrm{prl}$ and the distances between the pearls increase during coarsening.
Panel~(b) of Fig.~\ref{fig:Pearling_bead_coarsening} shows the pearl-absorption dynamics. For simplicity, we performed the simulations for a symmetric case. In an experiment, however, symmetry breaking can naturally be expected, in which case only one large pearl should remain at the end of the dynamics. The position of the center of a localized pearl is a soft translational mode. Therefore, in the presence of a noise source in an experiment, the pearl can be expected to wander along the vesicle axis until it reaches an end.

An approximately constant, end-localized pulling force initiates pearling instability at the vesicle ends. After a rapid front-propagation stage, a quasistationary chain of pearls forms. The finite elongation results from competition between the constant external forcing and the membrane bending energy, which increases upon extension.

We also find localized stationary solutions that describe individual free pearls. Their surface tension and pressure jump decrease monotonically with increasing pearl radius, resulting in directed fluid exchange between neighboring pearls: smaller pearls lose volume to larger ones. The late-time dynamics therefore consists of slow coarsening of the pearl structure.
In Ref.~\cite{Menager2002}, the quasi-equilibrium state of the pearl structure is interpreted as an indication of a shape with constant spontaneous curvature, i.e., an unduloid. Our results show that this interpretation is not necessary: localized pearls persist for a long time even without assuming constant spontaneous curvature.

\section{Pearling Instability in Extensional Flow}

As is known from experiments~\cite{Kantsler2008} and theoretical modeling~\cite{Narsimhan2015}, at a sufficiently high extensional strain rate, a vesicle loses stability with respect to longitudinal perturbations and undergoes the pearling instability. As a result, the initial elongated tubular region of the vesicle breaks up into a sequence of nearly spherical ``pearls'' connected by thin tubes.

Qualitatively, the situation is as follows. Because of membrane surface incompressibility, the surface tension acquires an additional contribution proportional to the strain rate. At a certain strain rate, the surface tension at the center of the vesicle becomes substantially larger than the critical value for the pearling instability of an infinite stationary cylinder.

In Ref.~\cite{Narsimhan2015}, comparison with experimental observations~\cite{Kantsler2008} reveals a qualitative difference in the dynamics of pearl formation: in the numerical simulations, the instability propagates from the ends, and pearls form there first, whereas in the experiments pearls initially appear at the center of the vesicle.

In the previous section, we discussed the dynamics of front propagation. However, for long vesicles, initial perturbations may also be important, as a pearling instability may develop somewhere in the central part of the vesicle before the front propagating from the ends reaches that region.

To investigate this scenario, we must not only model the dynamics from a given initial state $\mathbf{\mathcal{R}_0}$, but also investigate the Lyapunov stability of the time-evolving configuration, which was not done in Ref.~\cite{Narsimhan2015}.

Let us formulate the problem (see Fig.~\ref{fig:ext_flow_scheme}). Consider a vesicle in its equilibrium shape (see Appendix~\ref{app:equilib_shape}) placed at the focus of an axisymmetric extensional flow that is switched on instantaneously and maintained thereafter at a fixed strain rate $\dot\epsilon$. The flow velocity field in cylindrical coordinates is
\begin{equation}\label{eq:ext_flow}
	\mathbf{v}_\mathrm{ext} = \dot{\epsilon}(z\mathbf{e}_z - \rho/2 \mathbf{e}_\rho).
\end{equation}

\begin{figure*}
	\centering
	\includegraphics[width=0.7\linewidth]{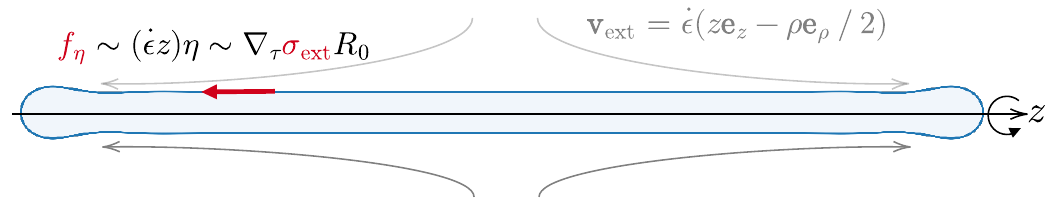}
	\caption{Schematic illustration of the dynamical problem in an extensional flow.}
	\label{fig:ext_flow_scheme}
\end{figure*}
The problem is to model the time evolution of the initial state using the equations in Section~\ref{sec:model_eqs}. The aim of this work is to investigate the mechanisms underlying pearl formation in a finite-length vesicle in an extensional flow, as well as the dynamics after pearl formation.

\subsection{Linear analysis}
It is worth noting that a complete Lyapunov stability analysis of this problem is technically very challenging even in the linear approximation, because the Jacobian $\hat{J}$ depends on time:
\begin{gather}
	\partial_t \mathbf{\mathcal{R}} = F[\mathbf{\mathcal{R}}], \mathbf{\mathcal{R}}(t) = \mathbf{\mathcal{R}}_\text{base}(t) + \delta \mathcal{R}(t) \implies \\
	\partial_t \delta \mathcal{R} = \hat{J}(t)\delta \mathcal{R}(t), \hat{J}(t)=\hat{\eval{\frac{\delta F}{\delta \mathcal{R}}}}_{\mathcal{R}_\text{base}(t)}.
\end{gather}

For sufficiently elongated vesicles, the initial stage of the pearling instability can be studied using the spectrum of the instantaneous velocity Jacobian $\hat{J}(0)$ evaluated at the initial equilibrium state.
This is due to a separation of time scales: at large surface tensions, the growth rate of the fastest-growing (most unstable) perturbation is proportional to the surface tension~\cite{Boedec2014}, ${\lambda \sim {\sigma}/{(\eta R_0)}}$, whereas the surface tension induced by the extensional flow is proportional to the square of the vesicle length, ${\sigma\sim {\eta R_0} (L/R_0)^2  \dot{\epsilon}}$. Consequently, the perturbation growth rate is much greater than the extensional-flow rate: ${\lambda \sim  (L/R_0)^2  \dot{\epsilon}\gg\dot\epsilon}$. In other words, the characteristic perturbation-growth time is much shorter than the characteristic time over which the shape changes during the overall smooth extensional dynamics. Therefore, the eigenmodes of the velocity Jacobian at the initial time, $\hat{J}(0)$, characterize the perturbation growth rates at the initial stage.

\subsubsection{Theoretical picture}
\begin{figure*}
	\centering
	\includegraphics[width=0.7\linewidth]{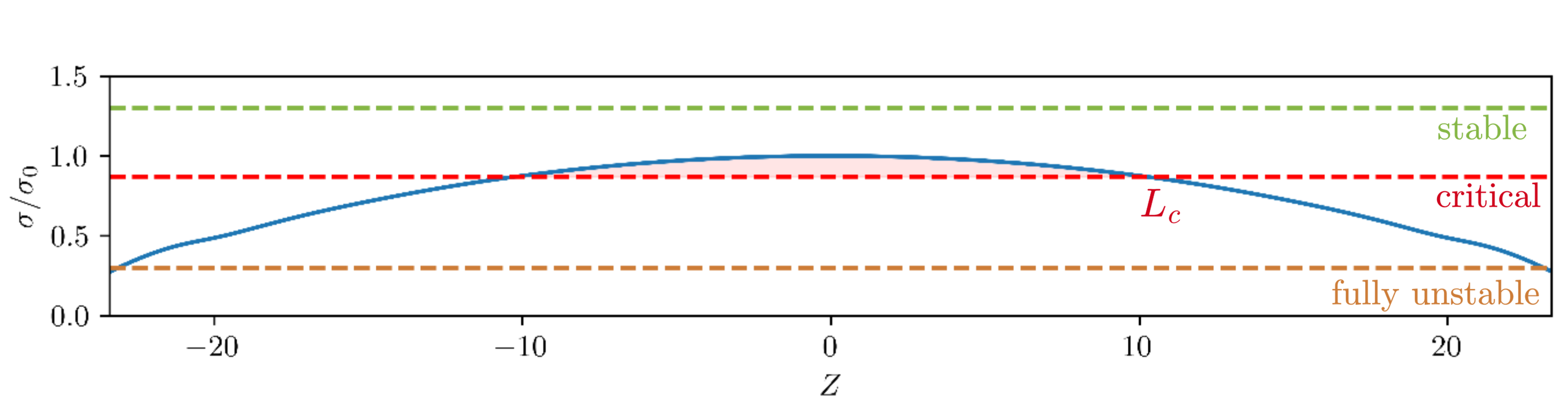}
	\caption{Profile of the flow-induced surface tension of a vesicle with a semiaxis ratio $L/R_0\approx 30$, normalized by the maximum $\sigma_0 = \sigma(z=0)$ (solid line), together with levels (dotted lines) corresponding to the critical tension for the infinite-cylinder problem at different strain rates. For intermediate strain rates, part of the vesicle is unstable, whereas the region closer to the ends is stable.}
	\label{fig:ext_flow_induced_sigma}
\end{figure*}

A significant feature of the problem in an extensional flow is the strong nonuniformity of the surface tension along the vesicle, because the surface-tension gradient (the Marangoni force) compensates for the tangential traction exerted by the extensional flow. The surface tension reaches its maximum at the center of the vesicle. Therefore, at a given strain rate, the total surface tension may locally be either below or above the critical value. The corresponding plots are shown in Fig.~\ref{fig:ext_flow_induced_sigma}.

The critical tension increases as the longitudinal size of the vesicle decreases, due to the discretization of the longitudinal perturbation spectrum in a finite vesicle (see Appendix~\ref{sec:model_normal_force}). In an extensional flow, the allowed region is smaller than the entire vesicle, so the critical tension at the center will be even higher.
Let us estimate the correction to the critical surface tension at the center of the vesicle caused by nonuniformity and localization.
To this end, we determine the size of the unstable region:
\begin{multline}
	\sigma(z) -\sigma_c\propto - (z/L)^2\implies \\ \sigma(L_c)=\sigma_{c|\infty} \ \implies (L_c/L)^2\propto {\sigma_c - \sigma_{c|\infty}}.
\end{multline}
Now observe that this contribution must be consistent with the contribution to the critical surface tension due to finite-size quantization of the spectrum [Fig.~\ref{fig:critical_model_force}(c)]:
\begin{equation}
	\sigma_c - \sigma_{c|\infty} \propto (R/L_c)^2\implies L_c\sim\sqrt{RL},
\end{equation}
which gives the correction
\begin{equation}
	\sigma_c - \sigma_{c|\infty} \propto \frac{R}{L}.
\end{equation}

It is worth noting that Ref.~\cite{Narsimhan2015} presents a numerical study that identifies critical perturbations in a finite-length cylinder with parabolic surface tension. The authors observed a very weak dependence on the boundary conditions for sufficiently elongated cylinders. Our analysis explains this observation as a localization effect. In addition, that work reports convergence of the critical surface tension at the center of the vesicle, but does not investigate its asymptotic behavior, which we have established.

In the experiment, however, the pearling-instability boundary itself is of less interest than a substantially supercritical regime in which many pearls form, since the instability boundary corresponds to small wavenumbers $k$ and to a single central pearl \footnote{Moreover, this case is more difficult to analyze because the adiabatic approximation (valid when modes grow faster than the extensional-flow rate) breaks down for slow-growing modes near threshold.}.
In this case, we are primarily interested in how the fastest-growing modes are modified by the nonuniform surface tension.

For uniform tension, these modes would be cosines and sines at the wavenumber $k_{\max}$ corresponding to the maximum of the planar spectrum $\lambda(k)$. Using analogous arguments, but now for the perturbation envelope at this wavenumber, one can explain the localization of this mode: to achieve a growth rate $\lambda$, a sufficiently large region of the vesicle must have a surface tension above the value required for that $\lambda$.

\begin{figure*}
	\centering
	\includegraphics[width=0.7\linewidth]{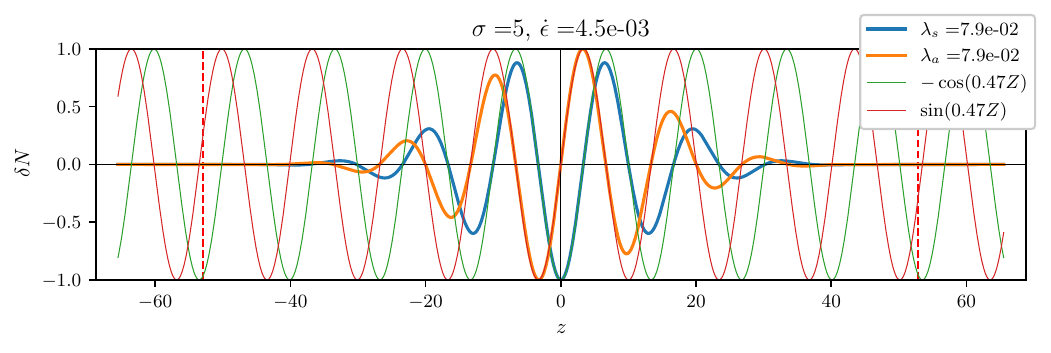}
	\caption{Fastest-growing modes of the velocity Jacobian in the initial state $L/R_0\approx 65.5 ( \mathcal{V}=0.185)$, for a central tension $\sigma(z=0)=5$. The normal displacement $\delta N(z)$ is plotted. We see a modulated cosine (the even mode) and sine (the odd mode). The boundaries of the ``allowed region,'' $\sigma(z)>3/2$, are marked by red dotted lines.}
	\label{fig:Marginal_modes_Sigma=5_Vcal=0.185}
\end{figure*}

An example of two fastest-growing modes obtained numerically from the Jacobian at the initial time for a vesicle with $L_0/R_0\approx 65.5$ is shown in Fig.~\ref{fig:Marginal_modes_Sigma=5_Vcal=0.185}.
Evidently, they are indeed a cosine and a sine multiplied by a localized envelope.

For an infinite cylinder with a parabolic surface-tension profile, the corresponding problem admits an analytical solution that yields an explicit form of the fastest-growing perturbations. The corresponding analysis is presented in Appendix~\ref{app:marginal_modes_parab}. The observed degeneracy of the even and odd modes is also explained there.

\subsubsection{Numerical results}
\begin{figure*}
    \centering
    \begin{subfigure}[b]{0.32\linewidth}
        \centering
        \includegraphics[width=\linewidth]{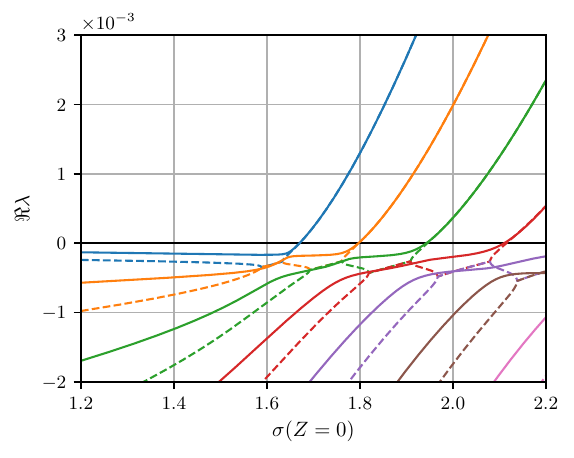}
        \caption{Eigenvalue spectrum.}
    \end{subfigure}
    \begin{subfigure}[b]{0.32\linewidth}
        \centering
        \includegraphics[width=\linewidth]{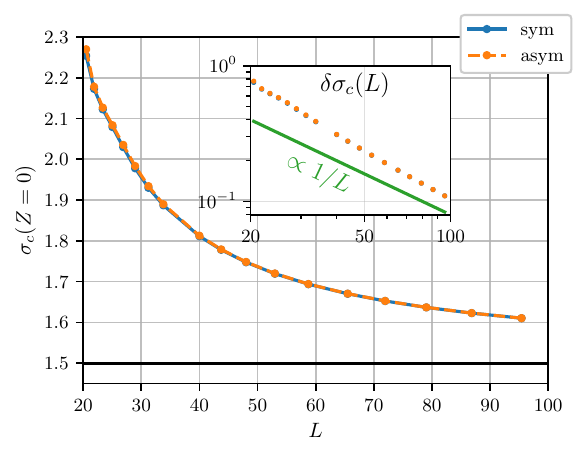}
        \caption{Critical tension.}
    \end{subfigure}
    \begin{subfigure}[b]{0.32\linewidth}
        \centering
        \includegraphics[width=\linewidth]{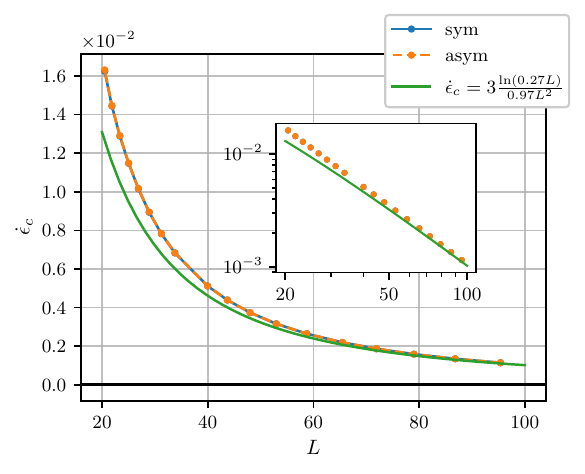}
        \caption{Critical strain rate.}
    \end{subfigure}
    \caption{Critical quantities for pearling in an extensional flow. (a) Real parts of the eigenvalues of the velocity Jacobian for a vesicle with $L/R_0\approx65.5$, $\mathcal{V}\approx0.185$, as functions of the total surface tension at the center. (b) Critical central surface tension as a function of vesicle elongation; the inset shows the excess over its asymptotic value $3/2$. (c) Critical strain rate as a function of the vesicle half-length.}
    \label{fig:critical_flow_quantities}
\end{figure*}

Using the numerical scheme for modeling the dynamics and the corresponding dynamical equations (see Appendix~\ref{app:gov_pril}), we determine the Jacobian of the dynamics at the equilibrium state in an extensional flow with an arbitrary strain rate $\dot \epsilon$ by numerical differentiation\footnote{This does not present a significant computational difficulty because the contribution of the external flow to the evolution velocity is linear in the strain rate $\dot\epsilon$, so the Jacobian can be written as $J=J_0 +\dot\epsilon J_{\mathrm{ext}}$. Thus, it is sufficient to compute two Jacobians.}.
The real parts of the eigenvalues $\lambda$ of the dynamical Jacobian at the initial time $\hat{J}(0)$ as functions of the maximum surface tension (the total tension at the center of the vesicle, $\sigma(z=0)$) are shown for one example in Fig.~\ref{fig:critical_flow_quantities}. It is useful to compare this plot qualitatively with Fig.~\ref{fig:critical_model_force}. As can be seen, the critical value of the surface tension at the center of the vesicle is somewhat greater than the value for an infinite cylinder with uniform tension, $\sigma_c=3\kappa/(2R_0^2)$. At the same time, panel~(b) of Fig.~\ref{fig:critical_flow_quantities} shows the asymptotic approach to this value. In the region of positive $\lambda$, the splitting between the even and odd modes becomes exponentially small, so the corresponding branches in the plot almost coincide, as explained in Appendix~\ref{app:marginal_modes_parab}.

After verifying the convergence of the critical surface tension at the center of the vesicle to the asymptotic value for an infinite cylinder with uniform tension, we can also obtain the leading asymptotic behavior of the critical strain rate $\dot{\epsilon}$: the surface tension induced at the center of the vesicle by this flow (shown in Supplementary Fig.~S1), must reach a value of $3$ in units of $\kappa/R_0^2$,\footnote{The difference between the critical surface tension for a cylinder and the asymptotic value of the equilibrium surface tension of an elongated vesicle (see \eqref{eq:Limited_eq_sigma_pressure}): $3=3/2 -(-3/2)$.} which is indeed seen in panel~(c) of Fig.~\ref{fig:critical_flow_quantities}.
In summary, the asymptotic critical strain rate for the development of the pearling instability is given by the simple relation:
\begin{align}
	\dot \epsilon_c^{\mathrm{prl}}\approx \frac{3 \kappa /R_0^2}{\tilde \sigma_0(L)},\\ \tilde \sigma_0(L) \approx \eta R_0 \,0.97\frac{(L/R_0)^2}{\ln(0.27 L/R_0)},
\end{align}
where the numerical constants are obtained by fitting the numerical data shown in Supplementary Fig.~S1.

\subsection{Nonlinear modeling results for pearl formation}

Let us describe the scenarios for the development of the pearling instability in an extensional flow.

The first scenario involves the development of the pearling instability from initial perturbations on the vesicle.
Naturally, our analysis assumes that these perturbations are not too large. However, because of exponential growth, the characteristic time for pearl formation depends only logarithmically weakly on the perturbation amplitude.

The second scenario consists of front propagation from the ends, where the vesicle is initially noncylindrical (see Appendix~\ref{app:equilib_shape}), toward the center. At moderate supercriticality, the front-propagation speed is of order unity in dimensionless variables, so for a long vesicle the front reaches the center only after a parametrically long time. This explains why initial perturbations in the central part of the vesicle must be considered. Note that in this situation the front propagates from a region of lower tension to a region of higher tension, unlike the setup with an optical tweezer~\cite{Granek1995}.

However, at intermediate supercriticality, only the central zone of the vesicle is locally unstable to pearling (according to the criterion for an infinite cylinder). Therefore, the usual scenario in which the instability propagates from the ends toward the center should not be sustained. In the absence of perturbations, the pearled configuration then develops according to a third scenario.
The reason is that even without pearling instability, the dynamics of unbounded extension in an extensional flow does not preserve cylindrical symmetry: there is a small gradient of the radial velocity, $\partial_z v_\rho \sim v_\rho z/L^2$. If the unstable region has a size as large as $L$, the overlap with fast modes with $k\sim 1/R$ is small in proportion to the vesicle elongation. Thus, for a sufficiently elongated vesicle, this mechanism is expected to be insignificant compared with noise.

Below, we present the results of nonlinear numerical modeling of vesicle dynamics in an extensional flow for all of the mechanisms described above. We consider different strain rates and demonstrate the influence of the initial fastest-growing perturbations on the observed configuration.
It should be emphasized at the outset that simulations with initial perturbations provide only a schematic picture of how the dynamics may proceed, because there are usually many modes with comparable growth rates. Therefore, when the initial perturbations are sufficiently large, the pearl-formation process is random.



\subsubsection{Central localization of the instability}

Let us now consider a regime in which the condition for local cylindrical instability is satisfied only in the central part of the vesicle, where $\sigma(z)R^2>3/2\kappa$ (see Supplementary Fig.~S2).
A comparison of the simulations with and without an imposed fastest-growing perturbation (Supplementary Fig.~S2) shows that pearls develop more slowly without the perturbation. Pearl nucleation then occurs through the third, slower mechanism associated with the dynamical loss of cylindrical symmetry.

\subsubsection{Strong flow}
\begin{figure*}
	\centering 
	\begin{subfigure}[b]{0.65\linewidth}
	\centering
	\includegraphics[width=\linewidth]{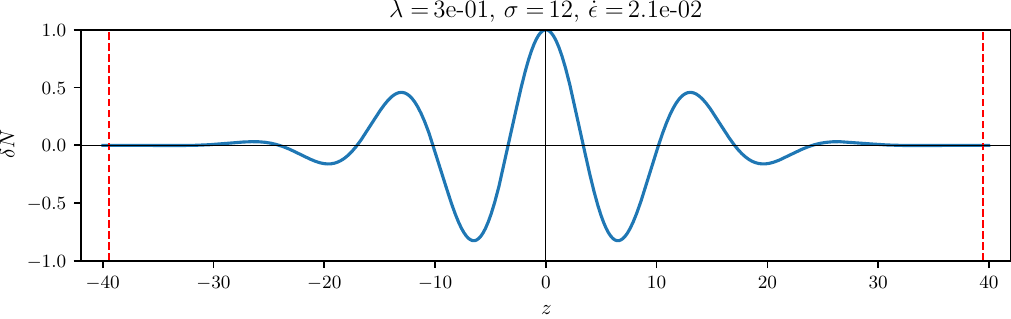}
	\caption{Fastest-growing mode.}
	\label{fig:marginal_mode_sigma=12_Vcal=0.236}
\end{subfigure} 
	\begin{subfigure}[b]{0.45\linewidth}
	\centering
	\includegraphics[width=\linewidth]{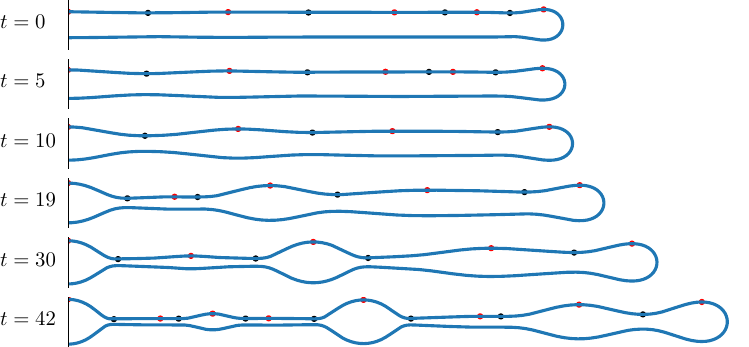}
	\caption{Evolution with a fastest-growing perturbation of amplitude $1/20$ added.}
	\label{fig:Pearling_elongational_Vcal=0.236_sigma=12_amp=0.05}
\end{subfigure}
	\begin{subfigure}[b]{0.45\linewidth}
	\centering
	\includegraphics[width=\linewidth]{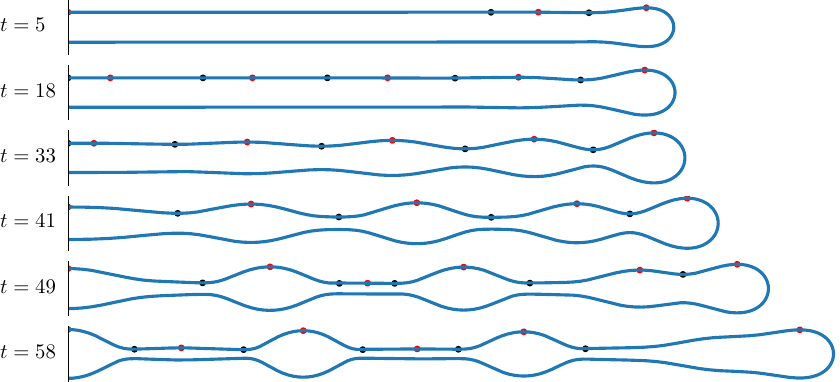}
	\caption{Evolution without an initial perturbation.}
	\label{fig:Pearling_elongational_Vcal=0.236_sigma=12_amp=0.}
\end{subfigure}
	\caption{Strong flow: development of the pearling instability in a vesicle with $L/R_0\approx 40$, $\mathcal{V}=0.236$ at $\sigma(z=0)=12$ and $\dot\epsilon\approx 2\cdot10^{-2}$. The fastest-growing mode shown in panel~(a) has eigenvalue $\lambda\approx 3\cdot10^{-1}$.}
	\label{fig:pearling_02_sigma=12}
\end{figure*}

In the situation in which the vesicle is locally unstable along its entire length and the mechanism of front propagation from the ends is available, this mechanism is observed in the absence of initial perturbations, as shown in Fig.~\ref{fig:Pearling_elongational_Vcal=0.236_sigma=12_amp=0.}. Adding a central fastest-growing perturbation at the initial time (Fig.~\ref{fig:marginal_mode_sigma=12_Vcal=0.236}) substantially changes the dynamics: pearls first form near the center and only later at the ends (Fig.~\ref{fig:Pearling_elongational_Vcal=0.236_sigma=12_amp=0.05}). In addition, the pearled state develops faster. It is worth noting that pearls also first appear in the central part of the vesicle in the experiment~\cite{Kantsler2008}.

\subsection{Pearling instability at a subcritical strain rate at late times}
In an extensional flow, there are two critical strain rates. One is associated with the loss of metastability of the elongated stationary shape and the transition to unbounded elongation~\cite{Kantsler2008, Narsimhan2014, Shishkin2026a}; the second is associated with the pearling instability discussed here. One might think that, at an intermediate strain rate, the vesicle elongates indefinitely without forming pearls. In fact, this is true only until substantial elongation occurs: once the vesicle has entered the unbounded-extension regime, the surface tension at the center eventually grows to the critical value, $\sigma(t) R^2(t)> 3/2\kappa$, and the pearling instability develops.

\begin{figure*}
	\centering 
	\begin{subfigure}[b]{0.75 \linewidth}
	\centering
	\includegraphics[width=\linewidth]{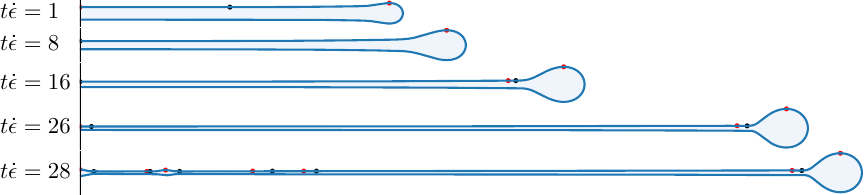}
	\caption{Vesicle evolution.}
	\label{fig:Infinite_elongation_Vcal=0.215_I=0.00363_N=800_symseries_plot}
\end{subfigure} 
	\begin{subfigure}[t]{0.6\linewidth}
	\centering
	\includegraphics[width=\linewidth]{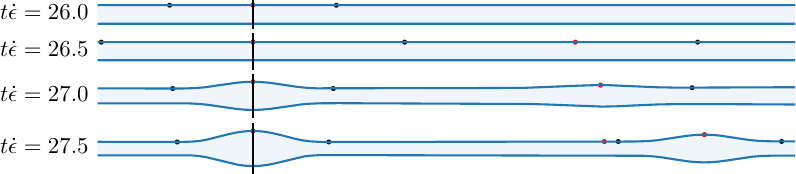}
	\caption{Enlarged view of the vesicle center at the moment of pearl formation.}
	\label{fig:Infinite_elongation_Vcal=0.215_I=0.00363_N=800_symseries_plot_pearls}
\end{subfigure}
	\begin{subfigure}[t]{0.35\linewidth}
	\centering
	\includegraphics[width=\linewidth]{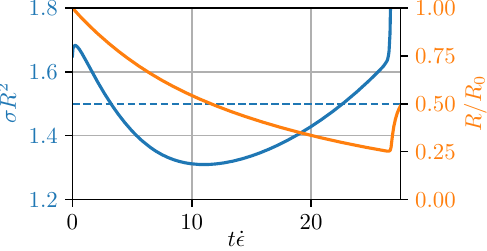}
	\caption{Time dependence of $\sigma R^2$ (left axis) and of the central radius (right axis).}
	\label{fig:Infinite_elongation_Vcal=0.215_I=0.00363_N=800_symSigma_over_time}
\end{subfigure}
	\caption{Pearling at a late stage of unbounded elongation at a strain rate between the unbounded-elongation and pearling thresholds. Panel~(b) shows an enlarged view of the vicinity of the vesicle center (black vertical mark) at the time of pearl formation; in panel~(c), $\sigma R^2$ is in units of $\kappa$.}
	\label{fig:Kantsler_pearls_after_elongation}
\end{figure*}

The growth of the critical parameter ${\Gamma(t) = \sigma_{\max} (t) R^2(t)/\kappa}$ can be obtained by estimating the surface tension of a cylinder of half-length $L$ and radius $R$ induced by the extensional flow: ${\sigma_{\mathrm{ext}} \sim \eta \dot \epsilon L^2 / R}$
(see Supplementary Fig.~S1). The surface tension induced by the effective elastic force $F_\kappa$ is estimated as ${\sigma_\kappa\sim {F_\kappa}/{R}=-\kappa{L}/{(S R)}}$.
Accordingly, the dimensionless critical parameters are $\Gamma_{\mathrm{ext}}\sim ({\eta \dot \epsilon}/{\kappa}) (L R)\,L$ and $\Gamma_{\kappa}\sim -{L R}/{S}$.
Asymptotically, $LR$ changes little during elongation, reflecting area conservation in the tube, $LR\sim S$. Thus, at sufficiently large $L$, the resulting $\Gamma$ eventually reaches the critical value and pearls form. However, two circumstances should be mentioned, because they justify assigning to the critical strain rate the value obtained from the Lyapunov analysis of the equilibrium shape:
\begin{enumerate}
		\item Numerical simulations of the dynamics show that during the initial stage (lasting several $\dot \epsilon^{-1}$), $LR$ decreases (some of the area is transferred to the spheres at the ends) faster than it grows, which initially causes the value of $\Gamma(t)$ to decrease. (see Fig.~\ref{fig:Kantsler_pearls_after_elongation})
		\item When the critical value of $\Gamma(t)$ is reached, the vesicle is already substantially elongated and its radius has accordingly decreased. For a vesicle with an equilibrium elongation of $L/R_0\approx 50$, the radius has decreased fourfold by this time (see Fig.~\ref{fig:Kantsler_pearls_after_elongation}). Therefore, the resulting pearls are substantially smaller than those formed when the pearling instability develops from the initial state.
\end{enumerate}

Fig.~\ref{fig:Kantsler_pearls_after_elongation} shows the vesicle dynamics at an intermediate strain rate and the time dependence of the critical parameter. The latter initially decreases, as in Ref.~\cite{Narsimhan2015}, but begins to increase at late times and reaches the critical value, after which pearls grow.

\subsection{After pearling: displacement of pearls toward the ends and secondary pearls}

\begin{figure*}
	\centering
	\includegraphics[width=0.8\linewidth]{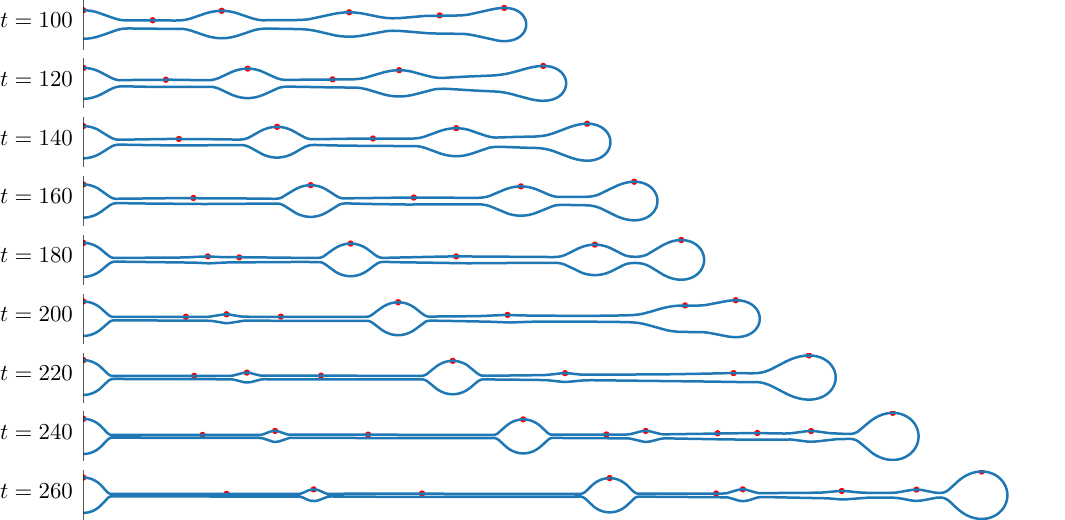}
	\caption{Dynamics of a vesicle with $\mathcal{V}\approx 0.236$ in an extensional flow with strain rate $\dot\epsilon \approx 1.3\cdot10^{-2}$. The process of rolling toward the ends and the formation of secondary pearls can be seen.}
	\label{fig:Cascade}
\end{figure*}

It is also worth discussing what happens to the vesicle in an extensional flow after pearls form. After the pearled structure has formed, the dynamics differs substantially from simple unbounded elongation of the entire structure.
Because the same argument that applies to an elongated vesicle also applies to the pearled state, the tubes between the pearls should also elongate indefinitely after the pearling instability develops. During this process, the critical parameters should increase, and secondary (and subsequent) pearls should therefore form, but with smaller sizes, as observed in Fig.~\ref{fig:Cascade}.

It can also be observed that, because the pearl has a soft mode corresponding to the position of its center, the pearls move toward the ends \footnote{More precisely, they roll toward the ends because, owing to the resistance to extension provided by the Helfrich force, the vesicle as a whole stretches at a lower rate than the flow, whereas the Helfrich energy depends only weakly on the position of the pearl's center of mass.}. This process can be observed in Fig.~\ref{fig:Cascade} and also in Fig.~\ref{fig:Pearling_elongational_Vcal=0.236_sigma=12_amp=0.}. The same phenomenon can be seen in experimental images~\cite{Kantsler2008, Kumar2021}.

Thus, the nonuniform surface tension in an extensional flow leads to the localization of the leading fastest-growing modes in the central part of the vesicle. However, the observed scenario of early pearl formation is determined by competition between this mechanism and front propagation from the ends. At late times, further elongation of the tubular regions leads to the successive formation of secondary pearls, so the resulting chain of pearls is not a quasistationary state.

\section{Discussion and Conclusions}

In this work, we have shown that the dynamics of the pearling instability in a finite vesicle depend substantially on the protocol of the external forcing: it determines both the spatial profile of the tension at the pearl-nucleation stage and the subsequent dynamics of the necklace of pearls.

The pearl-nucleation stage was studied within the full system of nonlocal hydrodynamic equations. For an end-localized force, we reproduced the front-propagation scenario~\cite{Bar-Ziv1994,Bar-Ziv1997,Goldstein1996,Olmsted1997}. For an extensional flow, we examined an additional pathway to pearl formation --- the growth of the instability from initial perturbations before the front reaches the center of the vesicle. Our linear stability analysis yielded an asymptotic expression for the critical extensional strain rate and showed analytically that the fastest-growing modes are localized near the center of the vesicle, where the tension is maximal, on a scale of order $\sqrt{LR}$. This result offers a possible explanation for the sequence observed experimentally by Kantsler et al.~\cite{Kantsler2008}, in which pearls first form in the central part of the vesicle and only later appear near its ends.

Once the first generation of pearls has formed, the subsequent dynamics differ fundamentally between the two protocols. Under a nearly constant end-localized pulling force, a quasi-equilibrium length is established, although a slow coarsening dynamics persists, driven by the transfer of fluid from smaller pearls to larger ones. We constructed an analytical description of this process in terms of free pearls --- stationary localized solutions of the balance equation. In an extensional flow, by contrast, no such quasi-equilibrium length exists: after the first generation, the necks continue to elongate, and the control parameter again reaches its critical value, inducing the development of secondary pearls. We attribute the drift of the pearls toward the ends to the existence of a soft translational mode of a localized pearl; this process is also observed experimentally~\cite{Kantsler2008, Kumar2021}. Separately, we showed that when the flow rate is below the critical value for the pearling instability of the initial equilibrium state, but is nonetheless sufficient to produce unbounded elongation, the control parameter first decreases and then, at longer times, grows until it reaches the critical value, giving rise to a delayed pearling instability. This refines earlier results on the process of unbounded elongation in an extensional flow~\cite{Kantsler2008,Narsimhan2014,Narsimhan2015,Shishkin2026a}.

In summary, we have shown that at the initial stage the external protocol sets the surface tension profile, while the initial noise substantially affects the outcome of the competition between the central modes and the front advancing from the ends. After the pearls have formed, their subsequent dynamics are governed by the evolution of the effective pulling force as the vesicle elongates, which in turn determines whether or not a quasi-equilibrium length exists.

The effects of nonaxisymmetric perturbations, membrane viscosity, and realistic dynamical noise lie beyond the scope of the present work and constitute a direction for future research. To our knowledge, the slow coarsening dynamics of pearls in finite vesicles has not yet been studied experimentally. The results obtained here point to the possibility of observing this process and may stimulate its further investigation.
The localized pearl solutions obtained here, together with the estimate of their characteristic lifetime, may also prove useful for interpreting slow processes observed experimentally, including in biological systems.

\section{Supplementary Material}

See the supplementary material for additional figures illustrating the surface-tension asymptotics, the central localization of the pearling instability, the flow fields near the pearling threshold, and the spectral problem for weakly nonuniform tension.

\begin{acknowledgments}
We are grateful to Professor V. V. Lebedev for valuable discussions throughout this work.
The study of nonlinear dynamics under a edge-localized force was supported by the Russian Science Foundation (Grant No. 23-72-30006), while the study of the pearling instability in a extensional flow was supported  by the Ministry of Science and Higher Education of the Russian Federation of Landau Institute for Theoretical Physics of the RAS.
\end{acknowledgments}

\section*{Competing Interests}
The authors declare that they have no competing interests.

\appendix

\section{Numerical Scheme}\label{app:gov_pril}

\subsection{Expressions for Physical Quantities in a General Parametrization of an Axisymmetric Vesicle}

We consider only axisymmetric shapes. The vesicle surface in the half-plane of cylindrical coordinates $\displaystyle ( \rho, z)$ can then be specified by the curve $\displaystyle \mathbf{R}( \tau ) \ =\ ( \mathcal{P}( \tau ) , \mathcal{Z}( \tau ))$, where $\tau\in[0,1]$ is a continuous parameter.

For numerical modeling, it is convenient to use a truncated Fourier series as a finite-dimensional approximation of the shape:
\begin{gather}
\begin{cases}
\mathcal{P}( \tau ) =\sum_{j=1}^N \mathcal{P}_{j} \varphi _{\rho j}\\
\mathcal{Z}( \tau ) =\sum_{j=0}^N \mathcal{Z}_{j} \varphi _{j}
\end{cases} ,\\
\varphi _{\rho j} =2\sin( \pi j\tau ) ,j\geqslant 1\ \\
\varphi _{j}      =2\cos( \pi j\tau ) ,j\geqslant 1;\ \varphi _{0} =1\ ,
\label{eq:finite_series}
\end{gather}
where, by virtue of smoothness, the Fourier coefficients $\displaystyle ( \mathcal{P}_{j} , \mathcal{Z}_{j})$ decay exponentially with the harmonic number $\displaystyle j$.

The first fundamental form of the surface is expressed through the metric in cylindrical coordinates $\displaystyle ( \rho ,z,\varphi )$:
\begin{equation*}
ds^{2} \ =\ dz^{2} +d\rho ^{2} +\rho ^{2} d\varphi ^{2} \ =\ {\left( \mathcal{Z}_{\tau }^{2} +\mathcal{P}_{\tau }^{2}\right)} d\tau ^{2} +\mathcal{P}^{2} d\varphi ^{2},
\end{equation*}
where $\mathcal{P}_\tau, \mathcal{Z}_\tau$ denote the corresponding first derivatives with respect to the parameter $\tau$.
The area element is then given by
\begin{equation*}
dS\ =\ \left( \mathcal{Z}_{\tau }^{2} +\mathcal{P}_{\tau }^{2}\right)^{1/2}\mathcal{P}\ d\tau d\varphi .
\end{equation*}
In particular, the surface area and volume of the vesicle are given by
\begin{equation*}
S\ =\ 2\pi \int _{0}^{1} \left( \mathcal{Z}_{\tau }^{2} +\mathcal{P}_{\tau }^{2}\right)^{1/2}\mathcal{P}\ d\tau ,\ V\ =\ \pi \int _{0}^{1} \mathcal{P}^{2} \mathcal{Z}_{\tau } d\tau .
\end{equation*}
The surface gradient operator is
\begin{equation*}
\nabla ^{\perp } \ =\ \mathbf{e}_\tau\frac{1}{\left( \mathcal{Z}_{\tau }^{2} +\mathcal{P}_{\tau }^{2}\right)^{1/2}} \partial _{\tau } \ +\ \mathbf{e}_{\varphi }\frac{1}{\mathcal{P}} \partial _{\varphi } ,
\end{equation*}
where $\mathbf{e}_\varphi$ is the unit basis vector associated with the azimuthal angle $\varphi$, while the tangent vector in the $ ( \rho, z) $ components is
\begin{equation*}
\mathbf{e}_\tau \ =\frac{\begin{pmatrix}
	\mathcal{P}_{\tau }, & \mathcal{Z}_{\tau }
	\end{pmatrix}}{\left( \mathcal{Z}_{\tau }^{2} +\mathcal{P}_{\tau }^{2}\right)^{1/2}}.
\end{equation*}
The unit normal vector is defined as: \begin{equation*}
\mathbf{n} \ =\ \frac{\begin{pmatrix}
	-\mathcal{Z}_{\tau }, & \mathcal{P}_{\tau }
	\end{pmatrix}}{\left( \mathcal{Z}_{\tau }^{2} +\mathcal{P}_{\tau }^{2}\right)^{1/2}}.
\end{equation*}
The principal curvatures are then given by
\begin{gather*}
H_{1} =\frac{\mathcal{Z}_{\tau } \mathcal{P}_{\tau \tau } -\mathcal{P}_{\tau } \mathcal{Z}_{\tau \tau }}{\left( \mathcal{Z}_{\tau }^{2} +\mathcal{P}_{\tau }^{2}\right)^{3/2}} ,\ H_{2} =-\frac{\mathcal{Z}_{\tau }}{\mathcal{P}\left( \mathcal{Z}_{\tau }^{2} +\mathcal{P}_{\tau }^{2}\right)^{1/2}},\\
H = H_1+H_2, K = H_1 H_2.
\end{gather*}
The Laplace--Beltrami operator is expressed as
\begin{equation*}
\Delta^\perp=\frac{1}{\left( \mathcal{Z}_{\tau }^{2} +\mathcal{P}_{\tau }^{2}\right)^{1/2}\mathcal{P}}\left( \partial _{\tau }\frac{\mathcal{P}}{\left( \mathcal{Z}_{\tau }^{2} +\mathcal{P}_{\tau }^{2}\right)^{1/2}} \partial _{\tau }\right) +\frac{1}{\mathcal{P}^{2}} \partial _{\varphi }^{2}. 
\end{equation*}
These relations yield an explicit form of the Helfrich force in an arbitrary parametrization in terms of the functions $\mathcal{P}(\tau), \mathcal{Z}(\tau)$ and their derivatives up to fourth order.

\subsection{Determination of the Membrane Velocity}
When the fluids inside and outside the vesicle are identical, the membrane-induced contribution to the velocity $\mathbf{v}_{\mathrm{mem}}$ can, by virtue of the linearity of the Stokes equation~\eqref{eq:Stokes_eq},
be found explicitly using the Oseen Green's function~\cite{Pozrikidis1992, Shishkin2026}: 
\begin{equation}
\mathbf{v}_{\mathrm{mem}} (\mathbf{r} )=\int \dd V_{1} \hat{G} (\mathbf{r} -\mathbf{r_{1}} ){\mathbf{F}}_{\mathrm{mem}}(\mathbf{r}_1),
\end{equation}
where the Cartesian components of the Oseen tensor are given by
\begin{equation}
\hat{G}_{ik} (\mathbf{r} )=\frac{1}{8\pi \eta r}\left( \delta _{ik} +\frac{r_{i} r_{k}}{r^{2}}\right).
\end{equation}
In the present case, the forces are concentrated on the vesicle surface; therefore, the response is expressed as a surface integral:
\begin{equation}
\mathbf{v}_{\mathrm{mem}} (\mathbf{r} )=\int  \hat{G} (\mathbf{r} -\mathbf{r_{1}} )\mathbf{f}(\mathbf{r}_1) \dd S_{1},\label{eq:surface_response}
\end{equation}
where the force is the sum of \eqref{eq:force_hel}, \eqref{eq:force_sigma}, and the external force $f_\mathrm{ext}$, if present.
The total fluid velocity is then the sum of the membrane-induced velocity and the external flow\eqref{eq:ext_flow}:
\begin{equation}
\mathbf{v}=\mathbf{v}_\mathrm{mem}+\mathbf{v}_\mathrm{ext}.
\end{equation}
In the numerical method, a local quadrature method is used after regularization of the integrals; see~\cite{Shishkin2026, Shishkin2026a}.

The surface tension profile must be determined from the condition that the total velocity has vanishing surface divergence \eqref{eq:surface_div_vel}\footnote{Surface tension induces a contribution to the membrane stress tensor such that the surface divergence of the velocity induced by this contribution compensates for the surface divergence of the flow generated by all other sources.}. To approximate the surface tension $\displaystyle \sigma(\tau) $, the truncated Fourier series \eqref{eq:finite_series} is used:
\begin{equation}
\sigma(\tau) =\sum _{n=0}^{n=N_{\sigma }} \sigma _{n} \varphi _{n}(\tau) .
\end{equation}
The coefficients ${\sigma_n}$ are determined by minimizing the $\displaystyle L_{2}$ norm of the residual of equation \eqref{eq:surface_div_vel}. This yields a system of linear equations for the coefficients $\{\sigma_n\}$, which is solved numerically~\cite{Shishkin2026a}.

Finally, because the bilayer is advected by the flow, the vesicle shape dynamics is determined by the normal component of the fluid velocity:
\begin{equation}
\partial_t \mathbf{R}\cdot \mathbf{n}=\mathbf{v}\cdot \mathbf{n},
\end{equation}
i.e., the normal component of the velocity $\partial_t \mathbf{R}$ equals the normal component of the fluid velocity.
The freedom to choose the tangential velocity is used to optimize the concentration of discretization nodes.
Because the resulting dynamical system is stiff, we use implicit Radau-type methods for its numerical solution.

\section{Asymptotic Equilibrium Shape of Prolate Vesicles}\label{app:equilib_shape}


In the absence of external forcing, the vesicle relaxes toward an equilibrium shape that minimizes the Helfrich energy \eqref{eq:helfrich_energy} at fixed area $S$ and volume $V$. As is well known~\cite{Seifert1991, Seifert1997}, the phase diagram contains a branch of locally stable\cite{Jaric1995} solutions corresponding to highly elongated configurations. In the limit $L/R_0\to\infty (\mathcal{V}\to0)$,
their central region asymptotically approaches a cylinder, whereas the shape near each end approaches a universal profile.
Below, we determine the universal asymptotic end profile, as well as the limiting values of the surface tension and pressure jump for highly elongated vesicles.
The equilibrium conditions for the vesicle require that the surface tension be uniform and equal to some value $\sigma_{eq}$ and that the normal force balance hold on the surface:
\begin{equation}
\Delta p_{\mathrm{eq}} =\sigma _{eq} H-\kappa \left( H^{3} /2-2HK+\Delta ^{\perp } H\right),
\label{eq:normal_balance}
\end{equation}
where $\Delta p_{\mathrm{eq}}$ is the fluid pressure jump across the surface ($p_{\mathrm{in}} - p_\mathrm{out}$).
For a cylinder of radius $R_0$ (the asymptotic shape far from the ends), this condition yields only a linear relation between the surface tension and pressure:
\begin{equation}
    \Delta p_{\mathrm{eq}} =\sigma _{eq}\frac{1}{R_0}-\kappa\frac{1}{2R_0^3}.
\end{equation}
To determine them uniquely for a closed vesicle at equilibrium, one can use the scale invariance of the Helfrich energy and the fact that the pressure jump and surface tension are Lagrange multipliers in the equilibrium optimization problem~\cite{Seifert1991}. Substituting a variation of the form $\mathbf{R}\to\mathbf{R}(1+\epsilon)\implies S\to S(1+\epsilon)^2, V\to V(1+\epsilon)^3$ into the general stationarity condition
\begin{equation}
-\delta \mathcal{F}_\kappa \ +\ \sigma_{eq} \delta S-\Delta p_{\mathrm{eq}}\delta V=0,\\
\end{equation}
yields the following necessary relation to first order in $\epsilon$:
\begin{gather}
    \sigma_{eq} S( 1+2\epsilon ) -\Delta p_{\mathrm{eq}}V( 1+3\epsilon ) =0\\
2\sigma_{eq} S-3\Delta p_{\mathrm{eq}}V=0.
\end{gather}
Substituting the expressions for the volume and area of an asymptotically long cylinder,
$S\sim 2\pi R_0 L,\ V\sim\pi R_0^2L$,
we obtain a second linear relation,
\begin{gather}
    4\sigma_{\infty} +3\Delta p_{\infty}R_0=0,
\end{gather}
and, together with \eqref{eq:normal_balance}, find the limiting values:
\begin{equation}
    \sigma_{\infty}= -\frac{3}{2}\frac{\kappa}{R_0^2}, \Delta p_{\infty}=-2\frac{\kappa}{R_0^3}.
    \label{eq:Limited_eq_sigma_pressure}
\end{equation}
The asymptotic end shape can now be obtained as follows.
We use the parametrization $\rho=\mathcal{P}(z)$ and measure all lengths in units of the asymptotic radius $R_0$. The quantities needed for substitution into the balance equation \eqref{eq:normal_balance} are then
\begin{equation*}
H_{1} =-\frac{\partial_z^2 \mathcal{P}}{({1+\mathcal{P}^{\prime 2}})^{3/2}},\ H_{2} =\frac{1}{\mathcal{P}\sqrt{1+\mathcal{P}^{\prime 2}}},
\end{equation*}
and the Laplace--Beltrami operator is written as
\begin{equation*}
\Delta ^{\perp } =\frac{1}{\sqrt{1+\mathcal{P}^{\prime 2}}\mathcal{P}}\left( \partial _{z}\frac{\mathcal{P}}{\sqrt{1+\mathcal{P}^{\prime 2}}} \partial _{z}\right).
\end{equation*}
To determine the end shape in dimensionless units ($R_0=\kappa=1$), the following fourth-order nonlinear differential equation must be solved:
\begin{equation}
2=\frac{3}{2} H+\left( H^{3} /2-2HK+\Delta ^{\perp } H\right)
\label{eq:eq_apex_task}
\end{equation}
with the boundary condition $\mathcal{P}(z\to \infty) \to1$.
The far-field asymptotic behavior can be found analytically by linearizing the equation in the small deviation from the cylinder $\delta \mathcal{P}$($\displaystyle \mathcal{P}=1+\delta \mathcal{P}$):
\begin{equation*}
-3[ \delta \mathcal{P}''+\delta \mathcal{P}] +2\delta \mathcal{P}''-\partial _{z}^{2}[ \delta \mathcal{P}''+\delta \mathcal{P}] =0.
\end{equation*}
Thus, the asymptotic deviation of the profile from the cylinder consists of damped oscillations:
\begin{multline}
\delta \mathcal P \approx Ae^{-\varkappa z}\sin( kz-\phi _{0}),\\ \varkappa =\sqrt{\frac{\sqrt{3} -1}{2}} ,\ k=\sqrt{\frac{\sqrt{3} +1}{2}}.
\end{multline}
A similar linear analysis of the asymptotic decay was presented in~\cite{Bozic2001}. That work also obtained the limiting values of the surface tension and pressure jump from the normal and longitudinal force balances on the cylinder, as well as the values of $\varkappa$ and $k$.

In contrast to~\cite{Bozic2001}, here the amplitude $A$ and phase $\phi_0$ are also determined: we solved the nonlinear problem described above numerically and obtained the  values $ A\approx 0.7$ and $\phi_0\approx0.24 \pi$.

\begin{figure}
    \centering
    \includegraphics[width=0.85\linewidth]{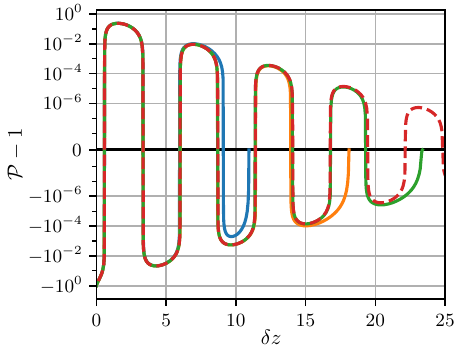}
    \caption{Deviation of the radius from unity as a function of the distance from the end of an equilibrium vesicle (different colors correspond to vesicles with different elongations $L/R_0$). One half of the vesicle is shown --- from the end to the plane of symmetry; all lengths are normalized by the vesicle radius at its center, $R_0$. The dashed curve shows the asymptotic profile obtained by solving problem \eqref{eq:eq_apex_task}.}
    \label{fig:long_shapes}
\end{figure}

For $L\gg R_0$, the vesicle asymptotically separates into two weakly interacting end regions connected by a cylindrical segment. Because the perturbation of the cylindrical profile due to each end decays exponentially, the interaction between the ends also becomes exponentially small as the length of the cylindrical segment increases. Consequently, the corrections to the limiting values of the pressure and surface tension are exponentially small; numerically, the relative correction is below $10^{-6}$ for $L/R_0>25$. The vesicle shape near the end is shown in Fig.~\ref{fig:long_shapes} for vesicles of different lengths; the oscillation period and exponential envelope are consistent with the calculations above.
This structure of the asymptotic profile makes it possible to obtain the energy of a highly elongated vesicle with exponentially high accuracy for $L/R_0\gg 1$:
\begin{equation}
	\mathcal{F} =2 \kappa \pi \frac{L}{R_0} + 2 \mathcal{F}_{\text{apex}},\  \mathcal{F}_{\text{apex}} \approx \, (2.5 \pi)\kappa.
\end{equation}
The first term corresponds to the cylindrical segment of half-length $L$, whereas the second is the total contribution of the two end regions, with the energy of one end $\mathcal{F}_{\text{apex}}$ shown explicitly.

Highly elongated vesicles are sensitive to thermal fluctuations~\cite{Schneider1984} because the modes associated with longitudinal bending are soft. The corresponding energy in the presence of a longitudinal curvature $1/R_{l}$ is
\begin{equation}
    \mathcal{F}_{l} = {\kappa \pi R_0} \int \frac{dz}{R_{l}^2}, 
\end{equation}
and for the typical, relatively small ratio $\kappa /{k_B T}\sim20$\cite{Dimova2020}, vesicles with a large aspect ratio $L/R_0$ are substantially bent by fluctuations~\cite{Kantsler2008}.

\section{Normal-Mode Perturbation Spectrum for the Model Force}\label{sec:model_normal_force}

In experiment on finite vesicles, the surface tension cannot be controlled directly: it arises indirectly, in a quasistatic manner, as a nonlocal response to external forcing through the surface-incompressibility condition for the bilayer. In particular, the surface-tension distribution depends on the surface shape even at fixed external forcing of the fluid. 
Because the mean curvature $H$ is nonuniform on any finite vesicle, unlike in the formulation of 
\cite{Boedec2014}, even the mean surface tension cannot be fixed in the linear regime.
Therefore, for a finite vesicle, it is natural to formulate the problem in terms of a prescribed external forcing and to regard the surface tension as the system response. This is particularly important when studying nonlinear dynamics, where a change in shape leads to a subsequent change in surface tension.

However, the direct application of a general extensional forcing changes both the surface tension and the base equilibrium shape. In this case, within a linear stability analysis of a fixed equilibrium shape, the change in surface tension cannot be studied independently of the change in the base state.

In this appendix, we consider a model problem for the pearling instability of a finite vesicle. To this end, we introduce a specially designed external forcing that preserves the original equilibrium shape in Appendix~\ref{app:equilib_shape} while changing the surface tension. This formulation is the most direct generalization of the classical pearling-instability problem for an infinite cylinder to a finite vesicle: a parameter analogous to the surface tension of the cylinder is varied at fixed base geometry. This allows the effect of finite size to be studied independently of changes in the equilibrium shape.

\begin{figure}
    \centering
    \includegraphics[width=\linewidth]{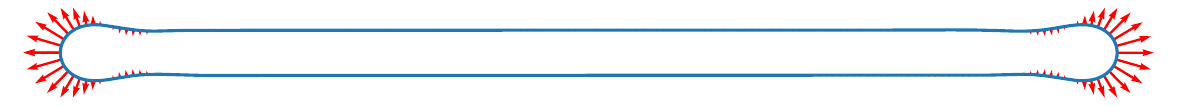}
    \caption{Equilibrium shape of a prolate vesicle. 
The arrows indicate the direction and relative magnitude of the model pulling force $f_\alpha\propto\,H-H_0$.}
    \label{fig:Initial_state_with_model_force}
\end{figure}

Naturally, such a forcing must be normal to the surface, and its profile is determined by the local mean curvature of the vesicle at equilibrium:
\begin{equation*}
f_{\alpha } =\alpha ( H-H_{0}) ,
\end{equation*}
where $\displaystyle \alpha $ is the amplitude of the applied force, $\displaystyle H$ is the local mean curvature, and $\displaystyle H_{0}$ is the curvature at the center of the membrane. 
Because the deviation of the curvature from its central value decays exponentially with distance from the ends of the prolate vesicle (see Fig.~\ref{fig:long_shapes}), the corresponding external force is also exponentially small in the central region and acts predominantly near the end regions (Fig.~\ref{fig:Initial_state_with_model_force}).

Importantly, the chosen forcing does not change the original equilibrium shape. The original normal force balance is $ \Delta p_{eq}=\sigma_{eq}H-f_\kappa$. After the external force is added, it becomes $ \Delta p'_{eq}=\sigma'_{eq}H-f_\kappa-\alpha(H-H_0)$. If we simultaneously set $ \sigma'_{eq}=\sigma_{eq}+\alpha,\qquad \Delta p'_{eq}=\Delta p_{eq}+\alpha H_0, $ then $ (\sigma_{eq}+\alpha)H-f_\kappa-\alpha(H-H_0) =\sigma_{eq}H-f_\kappa+\alpha H_0 =\Delta p'_{eq}$. Therefore, the original geometry remains an exact stationary solution as the parameter $\alpha$ is varied, whereas the surface tension changes by $\alpha$.
We emphasize that the chosen forcing is not intended to model a specific experimental stretching method. It is a specially designed model forcing that allows the surface tension to be varied at fixed base geometry. This formulation is therefore convenient for separately investigating the effect of finite size on the pearling-instability threshold and for directly comparing the finite-system spectrum with the results for an infinite cylinder.

We investigate the stability of the equilibrium state within linear stability analysis by analyzing the spectrum of normal-mode perturbations. 
We seek the time dependence of the perturbations in the form $\delta N\propto e^{\lambda t}$. A stable state then corresponds to $\Re \lambda<0$ for all modes, and the linear-stability boundary is defined by $\max_j\Re\lambda_j=0$. As $\alpha$ is increased further, modes with $\Re \lambda>0$ appear, and their amplitudes grow exponentially.

\begin{figure*}
    \centering
    \begin{subfigure}[b]{0.32\linewidth}
        \centering
        \includegraphics[width=\linewidth]{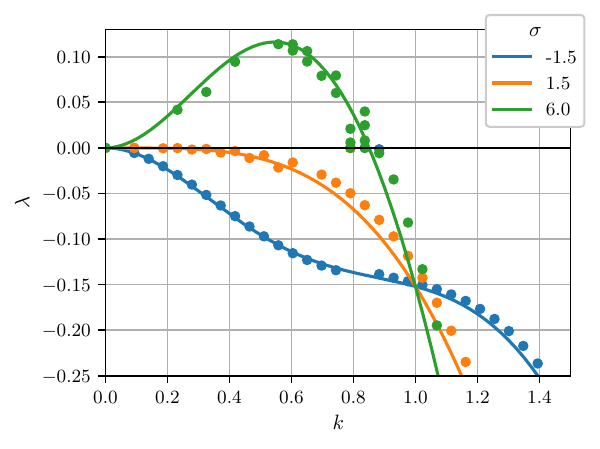}
        \caption{Normal-mode spectra.}
    \end{subfigure}
    \begin{subfigure}[b]{0.32\linewidth}
        \centering
        \includegraphics[width=\linewidth]{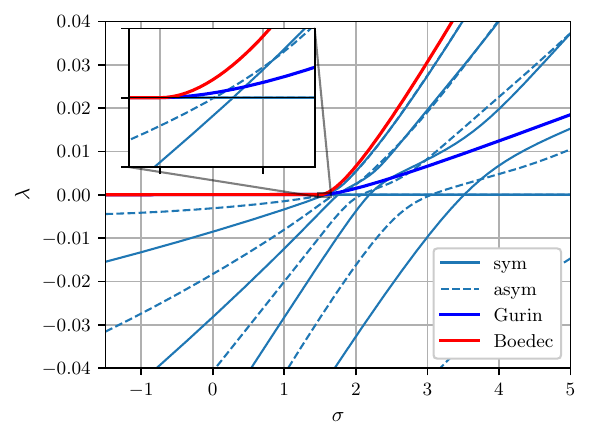}
        \caption{Upper spectral edge.}
    \end{subfigure}
    \begin{subfigure}[b]{0.32\linewidth}
        \centering
        \includegraphics[width=\linewidth]{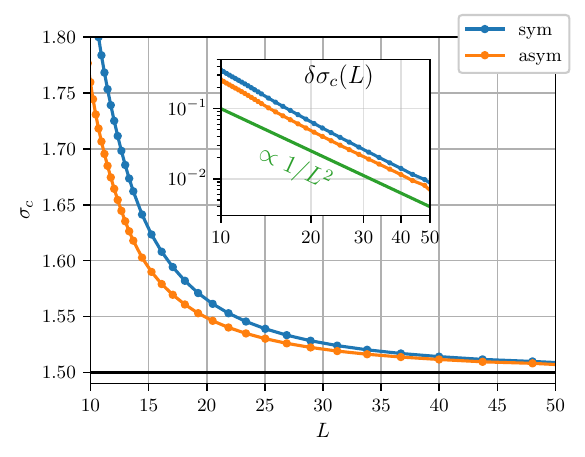}
        \caption{Critical tension.}
    \end{subfigure}
    \caption{Normal-mode spectra and finite-size threshold for the model pulling force. (a) Spectra compared with the infinite-cylinder curves. (b) Upper edge of the spectrum as a function of surface tension. (c) Critical surface tension as a function of vesicle elongation.}
    \label{fig:critical_model_force}
\end{figure*}

To compare a finite vesicle with the results for an infinite cylinder, we introduce a nominal analog of the wavenumber. We classify each eigenmode by the index $j_{\max}$ of the spatial harmonic with the largest weight in the expansion \eqref{eq:finite_series} and assign to it an effective wavenumber $k = \frac{\pi j_{\max} R_0}{2L}$, where $L$ is the half-length of the vesicle in the base state. This definition is used solely for visual comparison of the finite-system spectrum with the dispersion curve for an infinite cylinder and is not an intrinsic wavenumber of the finite vesicle.
The spectra for different amplitudes of the pulling force $\alpha$ (and the corresponding equilibrium values of $\sigma$) are shown in Fig.~\ref{fig:critical_model_force} (a). 
Even for a moderately prolate vesicle, the shape of the resulting spectrum qualitatively reproduces the dispersion relation for an infinite cylinder~\cite{Boedec2014}. As the vesicle length is increased further, the quantitative discrepancy decreases, as expected: the discreteness of the admissible modes becomes less important.

For a quantitative comparison, we construct the upper edge of the spectrum shown in Fig.~\ref{fig:critical_model_force} (b). The resulting data are consistent with~\cite{Boedec2014}, whereas the results of~\cite{Powers2010} and~\cite{Gurin1996} yield a substantially different dependence.

Panel~(b) of Fig.~\ref{fig:critical_model_force} shows that the critical surface tension for a finite vesicle is higher than that for an infinite cylinder. We determined the critical surface tension for a series of vesicles, and the results are presented in Fig.~\ref{fig:critical_model_force} (c). The asymptotic dependence of the correction to the critical surface tension on vesicle length can be obtained from simple finite-size-quantization arguments. 
For an infinite cylinder, the instability boundary occurs at zero wavevector, whereas a finite system has a minimum accessible value $k_{\min}\sim 1/L$. The critical tension is therefore slightly higher: it must be such that at this $k_{\min}$ the mode growth exponent $\lambda$ also becomes positive, $\lambda(k_{\min})>0$. Using the small-$k$ expansion of the spectrum from~\cite{Boedec2014}, $\lambda(k\ll1)\approx c_2(\sigma_{c|\infty}-\sigma)k^2+c_4 k^4$, we obtain $\sigma_c(k_{\min})-\sigma_{c|\infty}\propto k_{\min}^2\propto\ 1/L^2$, in agreement with the numerical results.

To illustrate the hydrodynamic nature of the instability, Supplementary Fig.~S3 shows the velocity fields corresponding to a perturbation at values of the external-forcing parameter $\alpha$ below and above the critical value.

\section{Fastest-Growing Modes under Weak Modulation of the Surface Tension}\label{app:marginal_modes_parab}

This appendix presents a theoretical analysis of the fastest-growing normal modes of prolate vesicles in an extensional flow.
The remainder of the analysis is carried out in dimensionless variables: lengths are scaled by $R_0$, tension by $\kappa/R_0^2$, and time by $t_\kappa$.

Suppose that the dynamics of perturbations of an infinite cylinder with tension $\sigma$ constant in space and time is described in the linear regime by

\begin{equation} 
\partial_t\psi = \hat{K}\psi+\sigma\,\hat{O}\psi, \label{eq:plain_uniform_task}
\end{equation}
where $\psi(z)$ is the deviation of the radius from unity, and $\hat{K}$ and $\hat{O}$ are dynamical nonlocal operators whose explicit form in Fourier space can be reconstructed from the solution of the spectral problem given in~\cite{Boedec2014}.
For a homogeneous infinite cylinder, the normal modes are plane waves $\psi_k\sim\exp(ikz)$:
\begin{equation}\label{eq:planar_spectrum}
\hat{K}\psi_k + \sigma \hat{O}\psi_k= \lambda_\sigma(k) \psi_k,
\end{equation} where $\lambda$ determines the corresponding growth rate of the perturbations.

The adiabatic approximation is used below. We consider a substantially supercritical regime in which the characteristic growth rate of the fastest-growing perturbations is much greater than the rate of change imposed by the extensional flow. Therefore, on the time scales relevant to the development of the instability, the temporal dependence of the spatially low-frequency component of $\sigma$ can be treated as quasistatic. 

Furthermore, for a smoothly modulated $\sigma(z)= \sigma_0-\frac{\sigma_2}{2}z^2, \sigma_2\sim 1/L^2\ll 1$, against a background of fastest-growing modes with a characteristic scale of order unity, $\sigma$ in \eqref{eq:plain_uniform_task} can be replaced by $\sigma(z)$ to leading order\footnote{In doing so, we neglect contributions expected to be small in the parameter $R_0/L$.}; accordingly, we obtain the spectral problem:
\begin{equation}
\hat{K}\psi_n(z) + \sigma(z)\hat{O}\psi_n(z) = \lambda_n \psi_n(z).
\end{equation}

It is convenient to solve this problem in Fourier space, where multiplication by $z^2$ transforms into $-\partial_k^2$:
\begin{equation}
\frac{1}{2}\sigma_2\partial_k^2 O(k)\psi_n(k) = \left[\lambda_n - \lambda_{\sigma_0}(k)\right]\psi_n(k),
\end{equation}
where we have immediately used the homogeneous spectrum \eqref{eq:planar_spectrum}.

Since we consider a substantially supercritical regime (see Supplementary Fig.~S4), the function $-\lambda_{\sigma_0}$ has the form of a double-well potential, with stiffness at the minima $k=\pm k_{\max}$ given by $\beta =\partial_k^2(-\lambda_{\sigma_0})$.
Therefore, the spectral problem can be interpreted as the problem of a quantum particle in a symmetric double-well potential (see Supplementary Fig.~S4). 

In the homogeneous problem, the normal modes are plane waves corresponding to delta functions in the Fourier representation. Spatial nonuniformity of the tension leads to a derivative with respect to $k$, that is, to an effective kinetic term in the spectral problem. As a result, the eigenfunctions acquire a finite width in wavenumber space.

This width can be estimated by balancing the contributions\footnote{In the vicinity of each maximum of $\lambda_{\sigma_0}(k)$, the function $O(k)$ varies on a scale of order unity, whereas the width of the localized state is $\delta k\ll1$. Therefore, to leading order, $O(k)$ can be replaced by $O(k_{\max})$.}:
\begin{equation}
\sigma_2 O(k_{\max})\frac{1}{\delta k^2}\sim \beta \delta k ^2 \implies \delta k\sim(\sigma_2 O(k_{\max})/\beta)^{1/4}
\end{equation}

Since the width of the Fourier transform and the spatial scale of the envelope are related by $\delta z\sim 1/\delta k$, for $\sigma_2\sim 1/L^2$ we obtain $ \delta k\sim L^{-1/2}, \qquad \delta z\sim L^{1/2}$. 

We observe states well localized in $k$ space for $\beta\sim1\implies\sigma-\sigma_c\sim1$.
When the distance between the two minima is sufficiently large, the wave functions localized in the vicinities of $\pm k_{\max}$ barely overlap. Therefore, the first two levels form an almost degenerate pair, and their splitting is exponentially small relative to the height of the barrier between the wells. The eigenfunctions of this pair have even and odd symmetry and can be represented as symmetric and antisymmetric combinations of states localized in the individual wells.
In real space, the corresponding even and odd combinations of modes with wavenumbers $\pm k_{\max}$ have the form $ \psi_{\mathrm{even}}(z)\sim A(z)\cos(k_{\max} z),\qquad \psi_{\mathrm{odd}}(z)\sim A(z)\sin(k_{\max}z),$ where $A(z)$ is a slowly varying localized envelope (see the example of the fastest-growing modes in Fig.~\ref{fig:Marginal_modes_Sigma=5_Vcal=0.185}). 

\bibliography{My_Library_AIP}

\end{document}


\title{Supplementary Information:\\Regimes of Pearling Dynamics in Tubular Vesicles}

\author{M. A. Shishkin}
\affiliation{Landau Institute for Theoretical Physics of the RAS, Chernogolovka, Moscow Region 142432, Russia}
\affiliation{HSE University, Moscow 101000, Russia}

\author{E. S. Pikina}
\affiliation{Landau Institute for Theoretical Physics of the RAS, Chernogolovka, Moscow Region 142432, Russia}
\affiliation{Oil and Gas Research Institute, RAS, Gubkina 3, Moscow 119917, Russia}

\date{}

\maketitle

The following figures provide supporting numerical data and supplementary views referred to in the manuscript.

\begin{figure}
    \centering
    \includegraphics[width=0.5\linewidth]{pic/pearling_ext_flow/Sigma_max_ext_flow.pdf}
    \caption{Flow-induced contribution to the surface tension at the center of an equilibrium vesicle as a function of the half-length ($\sigma$ is in units of $\eta R_0\dot{\epsilon}$, and $L$ is measured in $R_0$). Numerical results for different elongations and the selected asymptotic behavior (line). Inset: the ratio approaching the logarithmic asymptotics.}
      \vspace{4pt} 
    \footnotesize \textit{Alt-text:} Graph of flow-induced surface tension at the vesicle center versus half-length, with numerical results for different elongations closely matching the asymptotic curve already by a half-length of twenty; inset shows the ratio approaching logarithmic scaling.
    \label{fig:supp_sigma}
    
\end{figure}

\begin{figure}
    \centering
    \begin{subfigure}[b]{0.8\linewidth}
        \centering
        \includegraphics[width=\linewidth]{pic/pearling_ext_flow/Pearling_elongational_Vcal=0.185_I=0.0031217613465811603_Pert_amp=0.05_N=300_symmarginal_mode.pdf}
        \caption{Fastest-growing mode.}
    \end{subfigure}
    \begin{subfigure}[b]{0.8\linewidth}
        \centering
        \includegraphics[width=\linewidth]{pic/pearling_ext_flow/Pearling_elongational_Vcal=0.185_I=0.0031217613465811603_Pert_amp=0.05_N=300_symseries_plot.pdf}
        \caption{Perturbed evolution.}
    \end{subfigure}
    \begin{subfigure}[b]{0.8\linewidth}
        \centering
        \includegraphics[width=\linewidth]{pic/pearling_ext_flow/Pearling_elongational_Vcal=0.185_I=0.0031217613465811603_Pert_amp=0_N=300_symseries_plot.pdf}
        \caption{Unperturbed evolution.}
    \end{subfigure}
    \caption{Central localization of the instability. The vesicle has $L/R_0\approx65.5$, $\mathcal{V}=0.185$, and $\sigma(z=0)=3$. Panel (b) includes a fastest-growing perturbation of amplitude $1/20$, whereas panel (c) starts without an imposed perturbation.}
    \vspace{4pt} 
    \footnotesize \textit{Alt-text:} 
    Three-part figure on central localization of the instability: the fastest-growing mode oscillating and decaying toward the ends within an allowed region, shape snapshots with an imposed perturbation developing three pearls, and unperturbed evolution developing five pearls that appear later, starting near the center.
    \label{fig:supp_central}
\end{figure}

\begin{figure}
    \centering
    \begin{subfigure}[b]{0.92\linewidth}
        \centering
        \includegraphics[width=\linewidth]{pic/pearling_model_force/velocity_field_below_crit.png}
        \caption{Below the critical forcing amplitude.}
    \end{subfigure}
    \begin{subfigure}[b]{0.92\linewidth}
        \centering
        \includegraphics[width=\linewidth]{pic/pearling_model_force/velocity_field_above_crit.png}
        \caption{Above the critical forcing amplitude.}
    \end{subfigure}
    \caption{Flow fields for model pulling-force amplitudes below and above the critical value. Color indicates the fluid-velocity magnitude, and the lines show streamlines.}
          \vspace{4pt} 
    \footnotesize \textit{Alt-text:} Two-part figure of fluid-flow fields below and above the critical pulling-force amplitude, both showing internal vortex patterns with opposite circulation direction and a region of very slow flow near the vesicle ends comparable in size to the vesicle radius.
    \label{fig:supp_model_velocity}
\end{figure}

\begin{figure}
    \centering
    \includegraphics[width=0.6\linewidth]{pic/pearling_ext_flow/sheme_lambda_ext_flow.pdf}
    \caption{Sketch of the spectral problem in the Fourier representation for weakly nonuniform surface tension.}
          \vspace{4pt} 
    \footnotesize \textit{Alt-text:} Sketch of the spectral problem in Fourier space represented as a symmetric double-well potential, with a local parabolic approximation shown near one of the minima.
    \label{fig:supp_double_well}
\end{figure}